\pdfoutput=1
\documentclass[journal]{IEEEtran}

\let\ieeeappendix\appendix 

\usepackage{cite}
\usepackage{physics, amsmath,amssymb,amsfonts}
\usepackage{algorithmic}
\usepackage{graphicx}
\usepackage{textcomp}
\usepackage{xcolor}
\usepackage{booktabs}
\usepackage{multirow} %

\usepackage{tikz}
\usetikzlibrary{positioning, fit, arrows.meta, backgrounds}

\definecolor{cpuFill}{HTML}{F0EFEA}
\definecolor{cpuStroke}{HTML}{8B8985}
\definecolor{qpuFill}{HTML}{ECE3F4}
\definecolor{qpuStroke}{HTML}{7F65A0}
\definecolor{badgeFill}{HTML}{E0EAF6}
\definecolor{badgeStroke}{HTML}{4F7CB7}
\definecolor{containerStroke}{HTML}{B5B3AC}

\tikzset{
  MonSobel/.style={font=\sffamily},
  stage container/.style={
    draw=containerStroke,
    rounded corners=5pt,
    line width=0.5pt,
    inner sep=10pt,
  },
  stage label/.style={
    font=\bfseries\footnotesize,
    align=center,
  },
  step base/.style={
    rounded corners=3pt,
    line width=0.4pt,
    minimum width=4.4cm,
    minimum height=1.15cm,
    align=center,
    inner sep=3pt,
  },
  step gray/.style={step base, draw=cpuStroke, fill=cpuFill},
  step purple/.style={step base, draw=qpuStroke, fill=qpuFill},
  badge blue/.style={
    step base,
    draw=badgeStroke,
    fill=badgeFill,
    rounded corners=14pt,
  },
  flow arrow/.style={
    -{Stealth[length=3pt, width=3pt]},
    line width=0.6pt,
    draw=containerStroke!140,
  },
}

\usepackage{subcaption}
\usepackage{qcircuit}

\usepackage{comment}    %
\usepackage{color}      %
\usepackage{listings}   %

\definecolor{codegreen}{rgb}{0,0.6,0}
\definecolor{codegray}{rgb}{0.5,0.5,0.5}
\definecolor{codepurple}{rgb}{0.58,0,0.82}
\definecolor{backcolour}{rgb}{0.95,0.95,0.92}
\definecolor{codecyan}{rgb}{0.0,0.2,1.0}

\usepackage{comment}

\lstdefinestyle{mystyle}{
    commentstyle=\textcolor{codegreen},
    keywordstyle=\color{codecyan},
    numberstyle=\tiny\color{codegray},
    stringstyle=\color{codepurple},
    basicstyle=\ttfamily\footnotesize,
    breakatwhitespace=false,    
    breaklines=true,    
    captionpos=b,    
    keepspaces=true,    
    numbers=left,    
    numbersep=2pt,  
    firstnumber=auto,
    numberblanklines=false,
    showspaces=false,
    showstringspaces=false,
    showtabs=false,
    tabsize=2
}
\usepackage{hyperref}
\hypersetup{
    colorlinks=true,
    linkcolor=blue,    %
    citecolor=red,     %
    urlcolor=magenta    %
}
\usepackage[nameinlink]{cleveref}

\let\appendix\ieeeappendix 

\crefname{appendix}{Appendix}{Appendices}
\Crefname{appendix}{Appendix}{Appendices}
\crefname{subappendix}{Appendix}{Appendices}
\Crefname{subappendix}{Appendix}{Appendices}

\begin{document}

\title{MonSobel: Quantum-Assisted Sobel Edge Detection on NISQ Hardware}

\author{Christian~Mabasa~Pestano,
E.~Wes~Bethel,
Jan~Balewski,
and~Talita~Perciano%
\thanks{This work has been submitted to the IEEE for possible publication. Copyright may be transferred without notice, after which this version may no longer be accessible.}%
\thanks{(Corresponding authors: Christian Mabasa Pestano; Talita Perciano.)}%
\thanks{C.~M.~Pestano is with the Scientific Data Division, Lawrence Berkeley National Laboratory, Berkeley, CA 94720 USA (e-mail: cmpestano@lbl.gov).}%
\thanks{T.~Perciano is with the Scientific Data Division, Lawrence Berkeley National Laboratory, Berkeley, CA 94720 USA (e-mail: TPerciano@lbl.gov).}%
\thanks{E.~W.~Bethel is with the Computer Science Department, San Francisco State University, San Francisco, CA 94132 USA, and also with the Scientific Data Division, Lawrence Berkeley National Laboratory, Berkeley, CA 94720 USA.}%
\thanks{J.~Balewski is with the National Energy Research Scientific Computing Center, Lawrence Berkeley National Laboratory, Berkeley, CA 94720 USA.}%
}

\markboth{Preprint submitted to IEEE Transactions on Image Processing}%
{Pestano \MakeLowercase{\textit{et al.}}: MonSobel: Quantum-Assisted Sobel Edge Detection on NISQ Hardware}

\maketitle

\begin{abstract}

We present \texttt{MonSobel}, a quantum-assisted approach to edge detection that implements the Sobel operator with angle-encoded quantum circuits. 
This operator uses a smoothed finite difference to estimate the first-order spatial gradients of the image intensity in two orthogonal directions, and \texttt{MonSobel} computes either gradient for all pixels in an image region in parallel within a single circuit.
The pipeline encodes six shifted copies of the input image onto parallel data qubits in a single angle-encoded \texttt{QCrank} circuit, and then performs Sobel weighted-summation arithmetic directly on the encoded pixel values. 
To accommodate the limited circuit depth of current noisy intermediate-scale quantum (NISQ) hardware, we partition larger images into small tiles, each processed by an independent circuit. 
We verify correctness via ideal statevector simulation and characterize practical performance on three IBM Heron quantum processing units (QPUs) (Marrakesh, Kingston, and Pittsburgh) across shot counts, Pauli twirling depths, and tile sizes. 
The reconstructed gradients of $2{\times}2$ tiles reach a residual standard deviation of $\approx 0.05$ with respect to the classical Sobel output on a gradient scale of $[-1,1]$, compared with $\approx 0.03$ in ideal simulation. 
A $64\times 64$ pixel test image reconstructed from $2\times 2$ tiles achieves a structural similarity index measure (SSIM) of $0.82$ and a peak signal-to-noise ratio (PSNR) of $24.4\,\mathrm{dB}$ with respect to the classical Sobel output, compared with $0.90$ and $29.8\,\mathrm{dB}$ in ideal simulation.
Although \texttt{MonSobel} does not yet outperform the classical operator, these results indicate a viable path toward whole-image quantum Sobel processing as fault-tolerant hardware matures.

\end{abstract} %


\section{Introduction}
\label{sec:introduction}

Edge detection is a foundational image processing operation, supporting tasks from segmentation and feature extraction to object recognition~\cite{jing2022recent}. 
Quantum image processing (QImP) has emerged as an active research area~\cite{20YearsOfQIMP, yan2020quantum}, motivated by the prospect of performing pixel-level operations in parallel across an entire image via quantum superposition. Edge detection is a natural target for this approach, since classical implementations apply a fixed-size convolution kernel independently at each pixel, an operation well suited to circuits that can act on all pixel locations simultaneously.

Among existing approaches, \texttt{QSobel}~\cite{qsobel2015Zhang} provides a conceptual foundation for quantum Sobel filtering, but it leaves the gradient arithmetic as a black-box unitary. Quantum Hadamard Edge Detection (QHED)~\cite{quantumReviewForQSobelLimitations2017} was demonstrated experimentally on a four-qubit nuclear magnetic resonance (NMR) processor; however, it produces a binary edge map rather than the weighted neighborhood sum of the Sobel kernel. Hybrid edge detectors that evaluate small filter masks or pixel-pair comparisons on small image patches have since been run on superconducting quantum processing units (QPUs)~\cite{geng2022hybrid,goyal2026configurable}. Nevertheless, to our knowledge, the weighted $3{\times}3$ Sobel kernel has not yet been computed on current superconducting QPUs. \Cref{sec:quantum_sobel} discusses both approaches in more detail.

This paper introduces \texttt{MonSobel}, a quantum-assisted technique built on the \texttt{Monarq} framework~\cite{monarq} that addresses this gap.
\texttt{MonSobel} encodes shifted copies of the input image with \texttt{QCrank}~\cite{qcrank&qbart}, which provides a compact multi-channel angle encoding, and performs the Sobel weighted summation on the encoded values using the \texttt{EHands} protocol~\cite{ehands}. Each gradient is computed by a separate job and combined classically, which keeps the circuits shallow enough for current noisy intermediate-scale quantum (NISQ) hardware~\cite{preskill2018nisq}. Note that the classical Sobel operator remains far cheaper on current hardware, so the goal of this work is to provide the explicit arithmetic, tiling, and calibration needed to compute weighted image stencils on quantum hardware, and to quantify the accuracy that current QPUs can reach (\Cref{sec:discussion}).

The contributions of this paper are as follows:
\begin{itemize}
    \item A quantum-assisted Sobel circuit construction that combines \texttt{QCrank} multi-channel angle encoding of precomputed shifted images with an \texttt{EHands}-based weighted-summation subcircuit. This construction replaces the shift-and-store step and the black-box arithmetic of \texttt{QSobel} with explicit circuits, and it computes either Sobel gradient for all pixels of an image region in parallel within a single circuit.
    \item A shifted-image tiling strategy that allows large images to be processed as collections of independent small circuits while
    preserving correct boundary handling, including for tiles smaller than the $3{\times}3$ Sobel stencil.
    \item An empirical characterization of \texttt{MonSobel} on three IBM Heron QPUs (Marrakesh, Kingston, and Pittsburgh), which, to our knowledge, is the first computation of the weighted $3{\times}3$ Sobel kernel on superconducting QPUs. We examine the effects of shot count, tile size, and Pauli twirling (a form of randomized compiling, as implemented in Qiskit) on reconstruction accuracy, and we reconstruct a $64{\times}64$ edge map on hardware with a structural similarity index measure (SSIM) of $0.82$ with respect to the classical Sobel output, compared with $0.90$ for ideal simulation.
\end{itemize}

The remainder of this paper is organized as follows.
\Cref{sec:background} reviews relevant quantum image-encoding techniques and the \texttt{Monarq} framework components that
\texttt{MonSobel} builds on. \Cref{sec:implementation} describes
the \texttt{MonSobel} circuit construction, including preprocessing, encoding, the \texttt{EHands} gradient subcircuit, and the tiling strategy.
\Cref{sec:evaluation} presents ideal-simulation verification and hardware experiments on IBM QPUs.
\Cref{sec:discussion} discusses results, limitations, and directions for extending \texttt{MonSobel} to fault-tolerant hardware.

\section{Background and Related Work}
\label{sec:background}

\subsection{The Sobel Operator}

The Sobel operator~\cite{Sobel}, also referred to as the Sobel filter,
is a widely used edge detection technique that identifies pixels where
image intensity changes rapidly with respect to spatial position.
This edge detection algorithm calculates the gradients $G_x$ and $G_y$ along the $x$ and $y$ directions, respectively, by computing a weighted sum of each pixel's neighbors using the kernel windows in~\Cref{fig:sobel_kernels}.
\begin{figure}[h!]
\centering
\begin{tikzpicture}[
  font=\sffamily,
  cell/.style={
    rectangle, draw=black!60,
    minimum width=1.0cm, minimum height=1.0cm,
    inner sep=2pt, line width=0.4pt,
  },
  cornerlabel/.style={
    font=\scriptsize, color=black!70,
    anchor=south east, inner sep=2pt,
  },
  kernel label/.style={font=\itshape, anchor=north},
]

\node[cell] (gx00) at (0, 2) {$-1$};  \node[cornerlabel] at (gx00.south east) {$d_5$};
\node[cell] (gx01) at (1, 2) {$0$};
\node[cell] (gx02) at (2, 2) {$1$};   \node[cornerlabel] at (gx02.south east) {$d_3$};

\node[cell] (gx10) at (0, 1) {$-2$};  \node[cornerlabel] at (gx10.south east) {$d_1$};
\node[cell] (gx11) at (1, 1) {$0$};
\node[cell] (gx12) at (2, 1) {$2$};   \node[cornerlabel] at (gx12.south east) {$d_0$};

\node[cell] (gx20) at (0, 0) {$-1$};  \node[cornerlabel] at (gx20.south east) {$d_4$};
\node[cell] (gx21) at (1, 0) {$0$};
\node[cell] (gx22) at (2, 0) {$1$};   \node[cornerlabel] at (gx22.south east) {$d_2$};

\node[kernel label] at (1, -0.6) {$G_x$};

\begin{scope}[xshift=3.5cm]
\node[cell] (gy00) at (0, 2) {$-1$};  \node[cornerlabel] at (gy00.south east) {$d_5$};
\node[cell] (gy01) at (1, 2) {$-2$};  \node[cornerlabel] at (gy01.south east) {$d_1$};
\node[cell] (gy02) at (2, 2) {$-1$};  \node[cornerlabel] at (gy02.south east) {$d_4$};

\node[cell] (gy10) at (0, 1) {$0$};
\node[cell] (gy11) at (1, 1) {$0$};
\node[cell] (gy12) at (2, 1) {$0$};

\node[cell] (gy20) at (0, 0) {$1$};   \node[cornerlabel] at (gy20.south east) {$d_3$};
\node[cell] (gy21) at (1, 0) {$2$};   \node[cornerlabel] at (gy21.south east) {$d_0$};
\node[cell] (gy22) at (2, 0) {$1$};   \node[cornerlabel] at (gy22.south east) {$d_2$};

\node[kernel label] at (1, -0.6) {$G_y$};
\end{scope}

\end{tikzpicture}
\caption{Kernel windows used to compute the Sobel gradients $G_x$ and
$G_y$. The labels $d_0$--$d_5$ in the corner of each non-zero cell
indicate how that position is mapped to a data qubit in the
\texttt{MonSobel} circuit (\Cref{sec:circuit_design}). The same six
data qubits are reused for both gradients; only the position-to-qubit
mapping differs between the $G_x$ and $G_y$ jobs.}
\label{fig:sobel_kernels}
\end{figure}
\Cref{form:Gx} provides the $G_x$ calculation for a pixel at the coordinate $(i, j)$.

\begin{equation}
\label{form:Gx}
\setlength{\arraycolsep}{2pt}
\renewcommand{\arraystretch}{1.15}
\begin{aligned}
G_x(i,j) = \textstyle\sum \Bigg[ &
\begin{bmatrix}
-1 & 0 & 1\\
-2 & 0 & 2\\
-1 & 0 & 1
\end{bmatrix}
\odot {} \\[2pt]
&\begin{bmatrix}
I_{i-1,j-1} & I_{i-1,j} & I_{i-1,j+1}\\
I_{i,j-1} & I_{i,j} & I_{i,j+1}\\
I_{i+1,j-1} & I_{i+1,j} & I_{i+1,j+1}
\end{bmatrix}
\Bigg]
\end{aligned}
\end{equation}

The Sobel kernel is one of a broader family of small finite-difference operators used to approximate the image
gradient~\cite{farid2004differentiation}, and is often discussed alongside alternatives such as the Canny
detector~\cite{canny1986computational}, with surveys of the broader family appearing regularly in the image processing literature~\cite{jing2022recent}; it remains widely used due to its low computational cost and reasonable rotation invariance among $3{\times}3$ kernels.
The Sobel filter then combines the information from both gradients to calculate the gradient magnitude given in~\Cref{form:gradientMagnitude}. 

\begin{equation}
\begin{aligned}
   G=\sqrt{G_x^2+G_y^2}
\end{aligned}
  \label{form:gradientMagnitude}
\end{equation}

Some variants of the Sobel filter apply a thresholding step to the gradient magnitude to produce a binary edge map. \texttt{MonSobel} omits
this step so that its reconstructed gradients can be compared directly against the raw output of the classical Sobel filter.

While modern deep learning approaches such as holistically-nested edge detection~\cite{xie2017holistically} now define the state of the art on benchmark datasets, classical operators like Sobel remain valuable baselines and are the natural target for quantum-assisted implementations: they are well understood, lightweight, and have explicit algebraic forms that can be expressed as small quantum arithmetic circuits.

\subsection{Quantum Image Encodings}

Numerical data can be encoded into quantum circuits using several strategies~\cite{rath2024EncodingTypes}. Three are relevant to this work: \emph{basis} encoding, \emph{angle} encoding, and \emph{amplitude} encoding. \texttt{MonSobel} works within the angle-encoding family; basis and amplitude encoding appear in the prior work discussed in~\Cref{sec:quantum_sobel}.

\textit{Basis encoding} maps the binary representation of an integer directly to a computational basis state. 
For an $n$-bit integer
$x = \sum_{k=0}^{n-1} b_k 2^k$ with $b_k \in \{0, 1\}$, the encoding is
\begin{equation}
    \ket{x}_{\text{basis}} = \ket{b_{n-1}}\ket{b_{n-2}}\cdots\ket{b_0}.
    \label{eq:basis_encoding}
\end{equation}
Basis encoding is deterministic: in the absence of noise, a single shot suffices to recover the stored value. The trade-off is that it uses one qubit per bit and does not exploit the continuous amplitude space available in a quantum state.

\textit{Angle encoding} stores a real-valued parameter $\theta$ as a single-qubit rotation,
\begin{equation}
    R_y(\theta)\ket{0} = \cos\frac{\theta}{2}\ket{0} +
    \sin\frac{\theta}{2}\ket{1}.
    \label{eq:angle_encoding}
\end{equation}
Angle encoding is more compact than basis encoding, since a single qubit can
store a continuous value, but the encoded value must be recovered statistically
from the expectation value of a measurement operator, requiring many shots to reach a target precision. Encodings in this family differ in how the value is mapped to the angle: FRQI uses the pixel intensity directly as $\theta$, whereas \texttt{QCrank} and \texttt{EHands} use the EVEN convention described in \Cref{sec:even}, which \texttt{MonSobel} adopts throughout.

A third encoding strategy, \emph{amplitude encoding}, stores a length-$N$ data vector in the amplitudes of an
$\lceil \log_2 N \rceil$-qubit state. Amplitude encoding is the most compact of the three in terms of qubit count, but generic state-preparation circuits scale exponentially with the number of qubits, and the encoded values are recovered statistically through expectation values much like the angle-encoding case~\cite{rath2024EncodingTypes}. A comparison of the qubit count and circuit depth of several quantum image representations is given in~\cite{lisnichenko2023review}. \texttt{MonSobel} uses angle encoding throughout, which sits between basis and amplitude encoding in both
compactness and statistical cost.

\subsubsection{FRQI}
The Flexible Representation of Quantum Images (FRQI)~\cite{FRQI} is a foundational quantum image encoding technique that uses angle encoding for pixel values on a data qubit and basis encoding to map image address values to address qubits. An FRQI quantum state can be defined by~\Cref{form:FRQI}, where the image is assumed to be square with $2^n \times 2^n$ pixels, and $i$ is the pixel position index. 

\begin{equation}
  \begin{aligned}
 \ket{I(\theta)} = \frac{1}{2^n}\sum_{i=0}^{2^{2n}-1}
\left( \cos\theta_i \ket{0} + \sin\theta_i \ket{1} \right) \otimes \ket{i}, \\
\quad \theta_i \in \left[0, \frac{\pi}{2}\right]
  \end{aligned}
  \label{form:FRQI}
\end{equation}

\subsubsection{NEQR}

The Novel Enhanced Quantum Representation (NEQR)~\cite{zhang2013neqr} uses basis encoding for both pixel addressing and pixel values: an $8$-bit grayscale image requires $8$ data qubits per pixel, with each pixel's intensity stored in the computational basis of those qubits. Because the encoding is deterministic, a single shot suffices to recover any pixel value in the absence of noise, in contrast to the statistical recovery required by angle and amplitude encodings. The cost is significantly wider circuits, which become impractical on current superconducting hardware for non-trivial image sizes.

\subsubsection{MCQI/MCRQI}
Multi-Channel Representation for Quantum Images~\cite{MCQI} expands on FRQI by providing separate angle-encoded data channels for RGB data, allowing for the encoding of color images in quantum circuits.

\subsection{Quantum Sobel Filtering}
\label{sec:quantum_sobel}

\texttt{QSobel}~\cite{qsobel2015Zhang} is an early proposal for quantum Sobel edge detection. It extends FRQI by introducing additional data qubits that store the values of each pixel's neighbors, rather than the pixel value itself, and proposes a sequence of shift-and-store operations to populate these qubits from a single FRQI-encoded image. The gradient magnitude is then to be computed by arithmetic acting on
these stored neighbor values. Subsequent work has explored variants of the quantum Sobel construction based on NEQR, including two-direction~\cite{fan2019sobel}, improved four-direction~\cite{chetia2021improved}, and eight-direction~\cite{liu2022eight} gradient operators, as well as modified gradient arithmetic stages~\cite{ma2020demonstration}. Related NEQR constructions implement other edge operators, such as the Laplacian combined with zero crossing~\cite{fan2019laplacian}. More recent proposals compute the gradients entirely within the circuit model~\cite{sun2026fully}, or evaluate pixel differences on FRQI and QPIE states and apply the Sobel weighting classically~\cite{sohail2026gradient}. Moreover, generalized quantum convolution circuits have been used to apply Sobel and Laplacian filters to multidimensional data~\cite{jeng2023generalized}. To our knowledge, all of these works are evaluated through circuit construction, complexity analysis, or simulation, and none reports results on quantum hardware.

A separate approach, Quantum Hadamard Edge Detection
(QHED)~\cite{quantumReviewForQSobelLimitations2017}, computes an edge map directly from an amplitude-encoded image using a single Hadamard operation per qubit. QHED is strikingly compact in circuit depth. Yao et al. demonstrated it experimentally on a four-qubit nuclear magnetic resonance (NMR) processor with a $4{\times}4$ image, and in numerical simulation on a $256{\times}256$ binary image; they also note that the algorithm applies to grayscale images and to other platforms, such as superconducting and trapped-ion processors. However, the output it produces is a binary edge map based on two-pixel differences along one axis, rather than the weighted neighborhood sum required by the Sobel kernel; extending QHED to richer convolution stencils would require a substantially different circuit construction. Billias et al.~\cite{billias2025hybrid} decompose QHED into subimages and smaller subcircuits to reduce circuit depth, and evaluate this approach on large medical images with a simulated noisy IBM backend.

Some works have run edge detection on superconducting QPUs. Geng et al.~\cite{geng2022hybrid} replace the inner product between a small image patch and a derivative-style filter mask with a quantum artificial neuron, so that the circuit size remains fixed as the image grows, and apply this hybrid detector on IBM hardware to images of up to $256{\times}256$ pixels~\cite{geng2023real}. Goyal et al.~\cite{goyal2026configurable} compare neighboring pixel pairs with a swap test and produce edge maps of a $64{\times}64$ histopathology patch on several superconducting QPUs, combined with a noise-mitigation pipeline. The patch-based execution in these works is related to the tiling strategy of \texttt{MonSobel} (\Cref{sec:tiling}). However, none of them evaluates the weighted $3{\times}3$ Sobel kernel on the QPU: the quantum circuit computes either an inner product with a small filter mask or a pairwise pixel comparison.

Between these two prior approaches, \texttt{MonSobel} follows \texttt{QSobel}'s strategy of explicitly storing each pixel's
neighborhood, since this representation allows the gradient to be written as an explicit weighted sum of pixel values. However, \texttt{MonSobel} addresses two
specific limitations of \texttt{QSobel}'s proposal. First, the shift-and-store operation described requires copying quantum amplitudes from one register to another, which the no-cloning theorem forbids. Second, \texttt{QSobel} does not specify a concrete circuit
implementation for the arithmetic that computes the gradients, leaving this step as a black-box unitary. \texttt{MonSobel} replaces the shift-and-store with classical preprocessing of shifted images encoded into a multi-channel \texttt{QCrank} circuit (\Cref{sec:preprocessing}), and replaces the black-box unitary
with an explicit \texttt{EHands} weighted-summation subcircuit (\Cref{sec:circuit_design}).

A parallel direction in quantum image processing uses parameterized or random quantum circuits as feature extractors within hybrid classical-quantum convolutional architectures, exemplified by the foundational work on quantum convolutional neural networks~\cite{cong2019quantum} and the quanvolutional formulation~\cite{henderson2020quanvolutional}. These approaches pursue a fundamentally different goal, namely learning a representation rather than implementing a fixed operator. Therefore, they are complementary to the present work rather than directly comparable.

\subsection{The Monarq Framework}
\label{sec:monarq}

\begin{figure*}[ht!]
\centering
\resizebox{6.8in}{!}{%
\begin{tikzpicture}[MonSobel]

\node[stage label] (lab1) at (0, 6.45)
  {Classical preprocessing};
\node[stage label] (lab2) at (6.5, 6.45)
  {Quantum execution};
\node[stage label] (lab3) at (13, 6.45)
  {Classical post-processing};

\node[step gray] (p1) at (0, 5.40) {%
  {\bfseries\footnotesize Preprocess image}\\[1pt]%
  {\scriptsize Grayscale, rescale [$-$1, 1]}};

\node[step gray] (p2) at (0, 3.85) {%
  {\bfseries\footnotesize Build shifted copies}\\[1pt]%
  {\scriptsize Six neighbor views}};

\node[step gray] (p3) at (0, 2.30) {%
  {\bfseries\footnotesize Partition into tiles}\\[1pt]%
  {\scriptsize Small square regions}};

\node[step gray] (p4) at (0, 0.75) {%
  {\bfseries\footnotesize Build tile circuits}\\[1pt]%
  {\scriptsize \texttt{QCrank} $+$ \texttt{EHands}}};

\node[badge blue] (badge) at (6.5, 5.40) {%
  {\bfseries\footnotesize Runs twice}\\[1pt]%
  {\scriptsize One job per gradient direction}};

\node[step purple] (q1) at (6.5, 3.85) {%
  {\bfseries\footnotesize Transpile circuits}\\[1pt]%
  {\scriptsize QPU layout $+$ twirling}};

\node[step purple] (q2) at (6.5, 2.30) {%
  {\bfseries\footnotesize Submit and execute}\\[1pt]%
  {\scriptsize IBM Heron, $N$ shots/pixel}};

\node[step purple] (q3) at (6.5, 0.75) {%
  {\bfseries\footnotesize Measure outputs}\\[1pt]%
  {\scriptsize Pauli-$Z$ expectations}};

\node[step gray] (d1) at (13, 5.40) {%
  {\bfseries\footnotesize Decode values}\\[1pt]%
  {\scriptsize Expectations $\to$ gradients}};

\node[step gray] (d2) at (13, 3.85) {%
  {\bfseries\footnotesize Apply calibration}\\[1pt]%
  {\scriptsize Undo $1/8$, correct bias}};

\node[step gray] (d3) at (13, 2.30) {%
  {\bfseries\footnotesize Reassemble tiles}\\[1pt]%
  {\scriptsize Full $G_x$, $G_y$ fields}};

\node[step gray] (d4) at (13, 0.75) {%
  {\bfseries\footnotesize Combine gradients}\\[1pt]%
  {\scriptsize $G = \sqrt{G_x^2 + G_y^2}$}};

\begin{scope}[on background layer]
  \node[stage container, fit=(lab1)(p1)(p4)]    (stage1) {};
  \node[stage container, fit=(lab2)(badge)(q3)] (stage2) {};
  \node[stage container, fit=(lab3)(d1)(d4)]    (stage3) {};
\end{scope}

\draw[
  flow arrow,
  draw=black!80,
  line width=1.1pt
] (stage1.east) -- (stage2.west);

\draw[
  flow arrow,
  draw=black!80,
  line width=1.1pt
] (stage2.east) -- (stage3.west);

\end{tikzpicture}
}
\caption{Overview of the \texttt{MonSobel} pipeline. \textit{Classical
preprocessing} (left) converts the input image to grayscale, rescales it
to $[-1, 1]$, builds six neighbor-aligned shifted copies, partitions the
image into tiles, and constructs a \texttt{QCrank}\,+\,\texttt{EHands}
circuit for each tile. \textit{Quantum execution} (center) transpiles each
tile circuit with Pauli twirling, executes the batch on an IBM Heron
device, and reads out the Pauli-$Z$ expectation values; this stage runs
twice per image (badge), once for $G_x$ and once for $G_y$.
\textit{Classical post-processing} (right) decodes the expectation values,
applies a scale calibration that undoes the $1/8$ factor from the
\texttt{EHands} weighted summations and corrects for systematic hardware
bias, reassembles tile outputs into full $G_x$ and $G_y$ fields, and
combines them as $G = \sqrt{G_x^2 + G_y^2}$.}
\label{fig:OverviewDiagram}
\end{figure*}
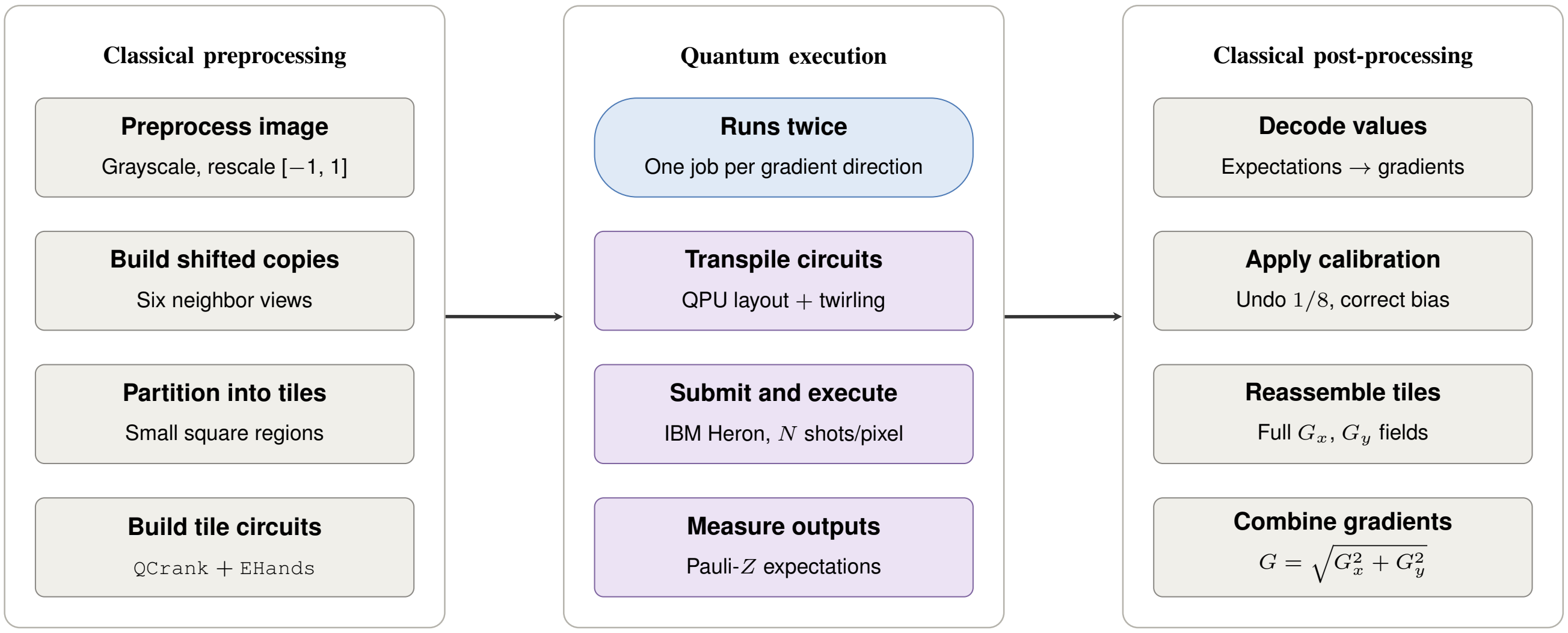

\subsubsection{QPIXL and QCrank}
QPIXL~\cite{qpixl} efficiently implements FRQI-style image encoding using uniformly controlled rotation gates. Its gate count scales linearly with image size, and its circuits consist only of $CNOT$ and $R_y$ gates, making it well suited to current quantum hardware.
\texttt{QCrank}~\cite{qcrank&qbart} extends this design to support multiple parallel data sequences, allowing several image-sized data arrays to be encoded simultaneously with gate depth that grows linearly in image size. Although \texttt{QCrank} cannot directly resolve the no-cloning issue inherent to \texttt{QSobel}, it provides an efficient alternative: rather than cloning a single FRQI-encoded image to gather neighbor information, \texttt{QCrank} encodes the precomputed shifted
copies of the image as independent data sequences in one circuit. This compact encoding makes \texttt{MonSobel} circuits feasible on current hardware at the tile sizes examined in \Cref{sec:evaluation}.

\subsubsection{EHands}
The \texttt{EHands}~\cite{ehands} protocol provides circuit designs for weighted summation, multiplication, and negation on angle-encoded values, supplying the arithmetic primitives that \texttt{QSobel} left as a black-box unitary. 
\texttt{EHands} can implement every Sobel-filter operation up to and including the squared gradient magnitude $G_x^2 + G_y^2$; only the final square root must be performed classically.
 
\subsubsection{EVEN}
\label{sec:even}
Both \texttt{QCrank} and \texttt{EHands} share the Expectation Value ENcoding
(EVEN) scheme, making the two frameworks compatible. \texttt{EVEN} stores a value
$v \in [-1,1]$ as the rotation angle $\theta = \arccos(v)$, so that $v$ is
recovered linearly from the Pauli-$Z$ expectation value (EV) on the data qubit,
$\langle Z \rangle = \cos\theta = v$. An EV is the average result obtained by measurement. When calculating EV with measurement counts, \Cref{form:EV} is used, where $P(0)$ and $P(1)$ are the probabilities that the measured outcome is 0 and 1, respectively, and $c_0$ and $c_1$ are the counts of shots where the measured qubit is 0 and 1, respectively. The linearity in $\langle Z \rangle$,
rather than in $\theta$, is what allows the \texttt{EHands} arithmetic blocks
to be composed into the cascade of \Cref{form:Sobel_Circ_Calc}.

\begin{equation}
  \begin{aligned}
EV &= P(0) - P(1) \\
&= 1-2P(1)  \\
&= 1-\frac{2c_1}{c_0+c_1}
  \end{aligned}
  \label{form:EV}
\end{equation}

\section{Implementation}
\label{sec:implementation}

\texttt{MonSobel} follows a hybrid classical-quantum-classical pipeline shown in~\Cref{fig:OverviewDiagram}. 
Classical preprocessing prepares six shifted copies of the input image and rescales pixel values to match the encoding range used by the quantum circuits (\Cref{sec:preprocessing}). For each image tile, a \texttt{QCrank} circuit encodes the shifted-image data into six parallel data sequences,
to which an \texttt{EHands} subcircuit is appended to compute either the $G_x$ or $G_y$ gradient on all pixels of the tile in parallel (\Cref{sec:circuit_design}). The resulting circuits are submitted to an IBM QPU, and on job completion the angle-encoded outputs are decoded
classically. Since each circuit computes a single gradient, we run separate jobs for $G_x$ and $G_y$; the squaring, summation, and square root yielding the gradient magnitude $G = \sqrt{G_x^2 + G_y^2}$ are all performed classically on the decoded gradient fields.

\subsection{Preprocessing}
\label{sec:preprocessing}

\begin{figure*}[h!]\centering
    \includegraphics[trim={0cm 0cm 0cm 0cm}, scale=.28]{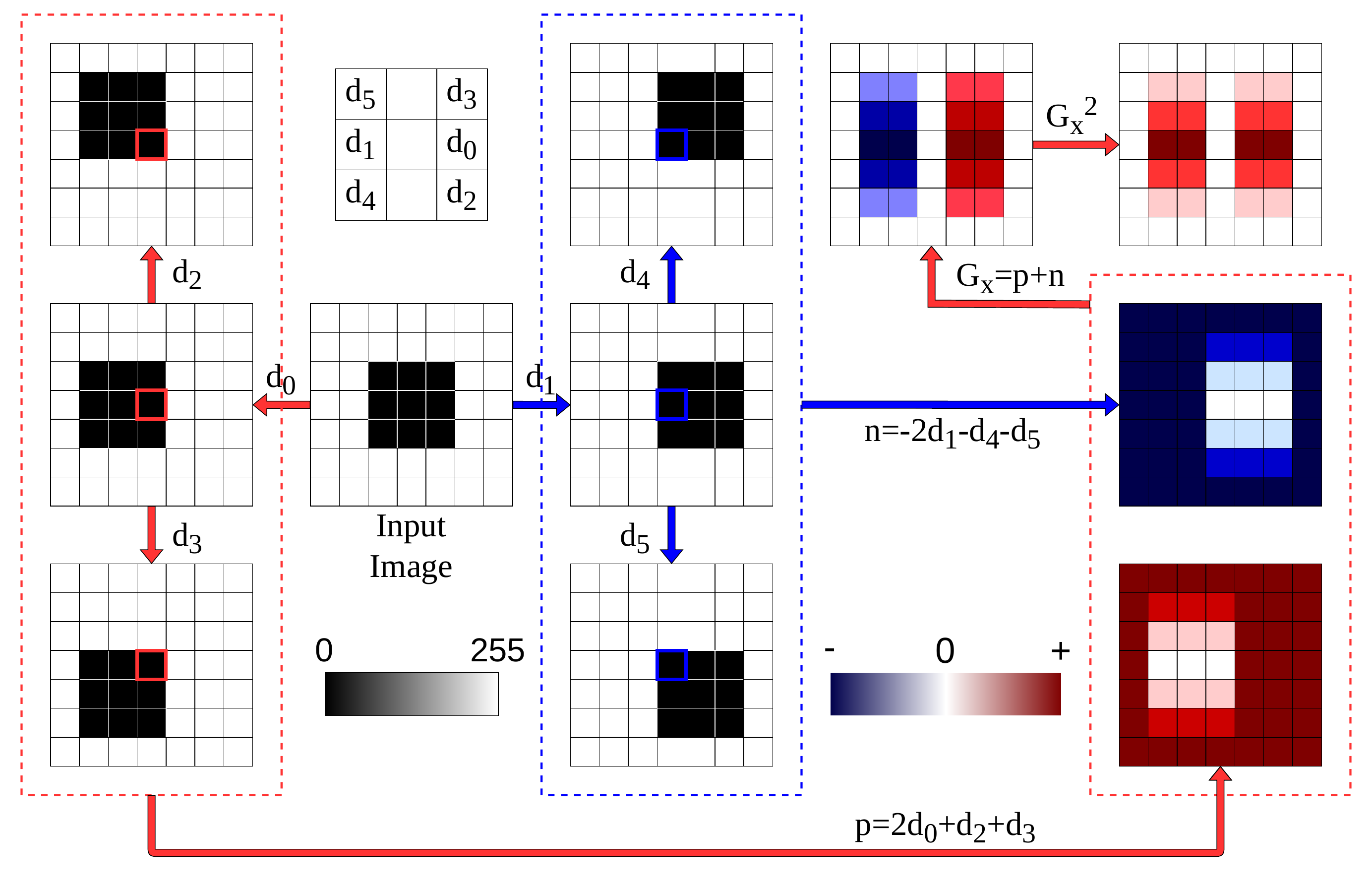}
    \caption{A visualization of how shifted images can be used for calculating the $G_x$ gradient of an image. Note that a shift provides the information of the neighbor in the opposite direction. Before the calculation of $p$ and $n$, the values are normalized from [0,255] to [-1,1] for compatibility with EVEN.}
    \label{fig:SlidingExample}
\end{figure*}

The input image is converted to grayscale if it is not already. We then construct six shifted copies of the image, one for each non-zero neighbor position in the Sobel kernel, with each copy shifted so that the corresponding neighbor's value sits at the pixel's own $(i,j)$ index. As a result, each pixel location in the
shifted-image stack carries, at the same $(i,j)$ index, the value of one of its six neighbors needed for the Sobel convolution (\Cref{fig:sobel_kernels}). 
\Cref{fig:SlidingExample} shows how the sliding technique produces a gradient output. 

A six-data-sequence \texttt{QCrank} circuit is then constructed, with channel $d_k$ bound to the $k$-th shifted image. Before binding, pixel values are linearly rescaled from the standard grayscale range $[0, 255]$ to
the $[-1, 1]$ range used by the \texttt{EVEN} scheme, so that all encoded values fall within the dynamic range of the \texttt{EHands} arithmetic blocks.

The shifted images are obtained with cyclic roll operations. Consequently, pixels at the image boundary receive neighbor values from the opposite side. To allow a fair comparison, we compute the classical reference, used as ground truth, on a padded copy of the image that carries the same wrapped values, so both implementations share the same boundary behavior. In the edge maps shown in \Cref{sec:Ex2}, we replace these boundary values with a constant padding value for presentation purposes. The binding of data qubits to neighbor positions for both gradients, together with an example of the roll operation, is given in \Cref{S-app:shifted}.

\subsection{Sobel Circuit Design}
\label{sec:circuit_design}

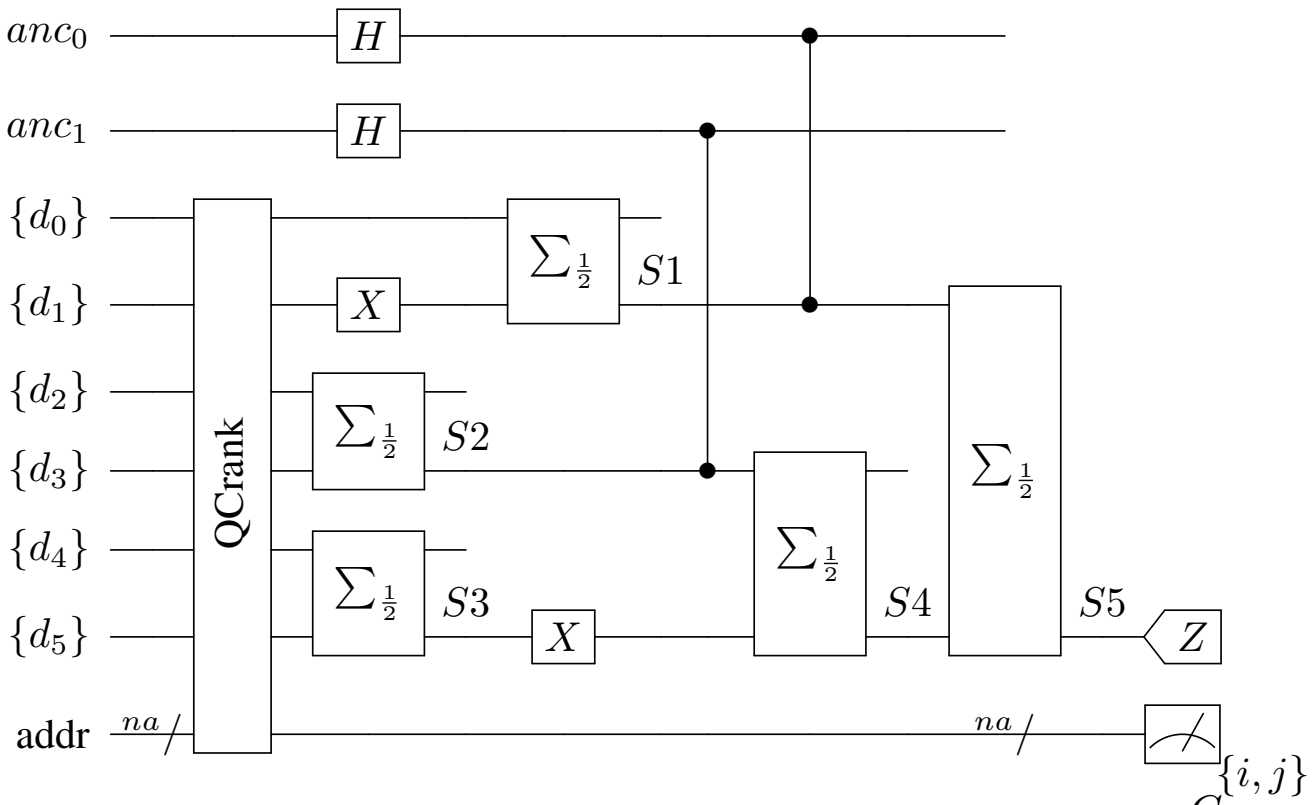
\begin{figure}[htbp]
\centering
\resizebox{3in}{!}{%
\Qcircuit @C=1em @R=1em {
    \lstick{anc_0}       & \qw          & \qw                                    & \gate{H}                          & \qw            & \qw                               & \qw            & \qw      & \ctrl{3}                         & \qw            & \qw \\
    \lstick{anc_1}       & \qw          & \qw                                    & \gate{H}                          & \qw            & \qw                               & \qw            & \ctrl{4} & \qw                              & \qw            & \qw\\
    \lstick{\{d_{0}\}}   & \qw          & \multigate{6}{\rotatebox{90}{QCrank }} & \qw                               & \qw            & \multigate{1}{\sum_{\frac{1}{2}}} & \qw            &          &                                  &                & &\\
    \lstick{\{d_{1}\}}   & \qw          & \ghost{\rotatebox{90}{QCrank }}        & \gate{X}                          & \qw            & \ghost{\sum_{\frac{1}{2}}}        & \ustick{S1}\qw & \qw      & \ctrl{0}                         & \qw            & \multigate{4}{\sum_{\frac{1}{2}}}\\
    \lstick{\{d_{2}\}}   & \qw          & \ghost{\rotatebox{90}{QCrank }}        & \multigate{1}{\sum_{\frac{1}{2}}} & \qw  \\
    \lstick{\{d_{3}\}}   & \qw          & \ghost{\rotatebox{90}{QCrank }}        & \ghost{\sum_{\frac{1}{2}}}        & \ustick{S2}\qw & \qw                               & \qw            & \ctrl{0} &\multigate{2}{\sum_{\frac{1}{2}}} & \qw            & \\
    \lstick{\{d_{4}\}}   & \qw          & \ghost{\rotatebox{90}{QCrank }}        & \multigate{1}{\sum_{\frac{1}{2}}} & \qw  \\
    \lstick{\{d_{5}\}}   & \qw          & \ghost{\rotatebox{90}{QCrank }}        & \ghost{\sum_{\frac{1}{2}}}        & \ustick{S3}\qw & \gate{X}                          & \qw            & \qw      &\ghost{\sum_{\frac{1}{2}}}        & \ustick{S4}\qw & \ghost{\sum_{\frac{1}{2}}} & \ustick{S5} \qw & \measuretab{Z}\\
    \lstick{\text{addr}} & ^{na}{/} \qw & \ghost{\rotatebox{90}{QCrank }}        & \qw                               & \qw            & \qw                               & \qw            & \qw      &\qw                               & \qw            & ^{na}{/} \qw               & \qw             & \meter        & \dstick{ \{{i,j}\}}
}%
}
\caption{The \texttt{MonSobel} circuit computing $\frac{G}{8} = \frac{d_2+2d_0+d_3-d_4-2d_1-d_5}{8}$, where $G$ is $G_x$ or $G_y$ depending on which shifted images are bound to $d_0,\ldots,d_5$ (\Cref{fig:sobel_kernels}).}
\label{fig:Sobel_Circ}
\end{figure}

Once the image is encoded, an \texttt{EHands} subcircuit is appended to the \texttt{QCrank} data qubits to compute the chosen gradient. The subcircuit is shown in~\Cref{fig:Sobel_Circ}; its arithmetic is detailed in~\Cref{form:Sobel_Circ_Calc}.
\begin{equation}
    \begin{aligned}
    &S1=\tfrac{1}{2}d_0 - \tfrac{1}{2}d_1 = \tfrac{d_0 - d_1}{2} \\
    &S2=\tfrac{1}{2}d_2 + \tfrac{1}{2}d_3 = \tfrac{d_2 + d_3}{2}\\
    &S3=\tfrac{1}{2}d_4 + \tfrac{1}{2}d_5 = \tfrac{d_4 + d_5}{2}\\
    &S4=\tfrac{1}{2}S2-\tfrac{1}{2}S3 = \tfrac{d_2+d_3-d_4-d_5}{4}\\
    &S5=\tfrac{1}{2}S1+\tfrac{1}{2}S4=\tfrac{2d_0 - 2d_1 + d_2 + d_3 - d_4 - d_5}{8} 
    \end{aligned}
    \label{form:Sobel_Circ_Calc}
\end{equation}
The subcircuit consists of three layers of weighted-summation ($\Sigma_{1/2}$) blocks: the first layer produces three intermediate partial sums $S_1$, $S_2$, and $S_3$ from disjoint pairs of data qubits; the second layer combines $S_2$ and $S_3$ into $S_4$; and the third layer combines $S_1$ and $S_4$ into the final value $S_5$. The two ancilla qubits at the top of the circuit, each prepared in $\ket{+}$ via a Hadamard gate, are not part of the $\Sigma_{1/2}$ blocks themselves; they implement two parity-flip operations needed whenever a summation cascades on top of another summation's output, canceling imaginary phase contributions that would otherwise corrupt the result (see \Cref{S-app:ehands_layers} for the layer-by-layer derivation). By construction, $S_5$ equals the target
gradient ($G_x$ or $G_y$) scaled by a factor of $1/8$; this constant scaling is reversed during classical post-processing.

\Cref{tab:2qbgates} summarizes how the circuit width and two-qubit gate count scale with image size, both for the ideal circuit layout of~\Cref{fig:Sobel_Circ} and after transpilation for IBM Marrakesh. 

\begin{table}[h!]
\centering
\caption{Circuit width and two-qubit gate count for the \texttt{MonSobel}
circuit at various square image sizes, shown pre-transpilation and after transpilation for IBM Marrakesh. Each row has four times the pixels of the row above; this roughly quadruples the two-qubit gate count and adds two qubits to the circuit width. This growth comes from the \texttt{QCrank} encoding stage; the
\texttt{EHands} arithmetic stage has fixed width and gate count independent of image size.}
\label{tab:2qbgates}
\begin{tabular}{@{}lrrr@{}}
\toprule
Image            & Width    & Pre-transpiled & Transpiled \\
size             & (qubits) & 2Q gates       & 2Q gates   \\
\midrule
$4 \times 4$     & 12       & 108            & 451        \\
$8 \times 8$     & 14       & 396            & 1\,107     \\
$16 \times 16$   & 16       & 1\,548         & 5\,804     \\
$32 \times 32$   & 18       & 6\,156         & 24\,069    \\
$64 \times 64$   & 20       & 24\,588        & 102\,781   \\
$128 \times 128$ & 22       & 98\,316        & 421\,309   \\
\bottomrule
\end{tabular}
\end{table}

\subsection{Tiling}
\label{sec:tiling}

The circuit width and two-qubit gate count of a single \texttt{MonSobel} circuit grow with image size (\Cref{tab:2qbgates}), which limits the image sizes that can be processed in one circuit on current NISQ
hardware. 
To process larger images, we partition the image into non-overlapping tiles and construct an independent \texttt{QCrank}+\texttt{EHands} circuit for each tile. 
The construction places no constraint on tile shape: a tile of $p$ pixels
requires $\lceil \log_2 p \rceil$ address qubits regardless of how those pixels
are arranged. We use square tiles throughout this work for simplicity of
reconstruction, and report results for $2\times2$ and $4\times4$ tiles.
Tiling also improves classical simulation runtime when verifying the framework on ideal simulators.

Most importantly, the \emph{shifted images} used as input to each tile's circuit are constructed from the full original image, not from the tile's pixel content alone. As a result, each tile's data sequences contain correct neighbor information for every pixel in the tile, including those at tile boundaries; thus, tiling does not introduce additional error at tile boundaries beyond the per-tile circuit noise. Referencing the original full image also allows for tiles smaller than the $3{\times}3$ Sobel stencil window. We verified this property under ideal simulation by comparing full-image and $2{\times}2$ tiled outputs on three test images; in all cases, the residual mean of the difference is within $0.005$ of zero (\Cref{S-app:tiling_verification}).

\section{Evaluation}
\label{sec:evaluation}

We evaluate \texttt{MonSobel} in two stages.
First, ideal \texttt{qiskit-aer} statevector simulations verify the correct functioning of the individual \texttt{EHands} arithmetic blocks and the assembled \texttt{MonSobel} circuit on randomized inputs (\Cref{sec:EX1}). 
Second, we characterize practical performance on three IBM Heron QPUs
across three experimental axes (shot count per pixel, Pauli twirling
depth~\cite{wallman2016noise,hashim2021randomized}, and tile size) and demonstrate edge-detection results on a $64{\times}64$ test image (\Cref{sec:Ex2}).

\subsection{Methodology}
\label{sec:methodology}

Our evaluation measures how the accuracy of the \texttt{MonSobel} reconstruction on current NISQ hardware varies with three controllable parameters: shot count per pixel, Pauli twirling depth, and tile size.
Throughout, the residual for a pixel is defined as the decoded expectation
value minus the classical Sobel reference for that pixel scaled by the constant
$1/8$ introduced by the \texttt{EHands} weighted-summation chain (\Cref{form:Sobel_Circ_Calc}). Residuals are therefore reported in the encoded
units of the EVEN scheme, in which values lie in $[-1,1]$, and are directly
comparable to the shot-noise floor $1/\sqrt{N}$ for $N$ shots per pixel. The
$1/8$ factor is undone only when reconstructing gradient fields for display
(\Cref{fig:OverviewDiagram}).

Two statistics characterize each run: the residual standard deviation and the
slope of a least-squares fit of decoded against reference values. 
The slope isolates the systematic scale compression discussed below, while the residual standard deviation captures the remaining scatter. Representative runs are additionally shown as a residual histogram and a decoded-versus-reference scatter plot (\Cref{fig:Ideal_Graphs}).  The simulated quantum $\mathrm{EV}$ values used in \Cref{subfig:Ideal_Graph_res_statevector} and \Cref{subfig:Ideal_Graph_comparison_statevector} were calculated through the statevector probabilities of the \texttt{MonSobel} circuit, while the EVs used in \Cref{subfig:Ideal_Graph_res} and \Cref{subfig:Ideal_Graph_comparison} were calculated by simulating a \texttt{MonSobel} circuit job under ideal conditions with 2000 shots per pixel. 

The hardware results require an additional per-job calibration step, described in \Cref{sec:Ex2}, which maps the raw $\mathrm{EV}$ values to adjusted values $\widehat{EV}$.

The shot-count experiment (\Cref{sec:exp_Shots}) sweeps shots per pixel through $\{250, 500, 1000, 2000, 4000\}$. The Pauli twirling experiment (\Cref{sec:exp_RC}) sweeps Pauli twirling depth through
$\{4, 8, 12, 16, 20\}$, with an additional untwirled control. Both run on a $10{\times}10$ randomly generated image for 100 data points per configuration, using both $2{\times}2$ and $4{\times}4$ tile sizes.
The two-tile-size comparison serves two purposes: it shows how reconstruction quality scales with per-tile circuit size, and it motivates the tiling approach itself, since full-image circuits at $10{\times}10$ and beyond produce essentially pure noise on current hardware. The best-performing shot count, QPU, and twirling depth from
these sweeps are then carried into a $64{\times}64$ edge-detection demonstration (\Cref{sec:exp_Jeep}).

\subsection{Computational Platform and Software Environment}
\label{sec:platform}
Circuits were constructed and analyzed using Python 3.13.0 with \texttt{qiskit} 2.1.1 and \texttt{qiskit-ibm-runtime} 0.40.1. Ideal statevector simulations were executed with \texttt{qiskit-aer} on the GPU partition of NERSC's Perlmutter supercomputer. 

We ran hardware experiments on three IBM Heron QPUs (Marrakesh, Kingston, and Pittsburgh) chosen for having the lowest reported two-qubit error rates at the time the experiments were executed, as characterized by IBM's layer fidelity benchmarking protocol~\cite{mckay2023benchmarking}. Marrakesh and Kingston are Heron r2 devices; Pittsburgh is a Heron r3 device.

\subsection{Experiment 1: Circuit verification via statevector simulation}
\label{sec:EX1}

\begin{figure*}[h!]\centering
    \begin{subfigure}[t]{0.45\textwidth}
        \includegraphics[scale=.35]{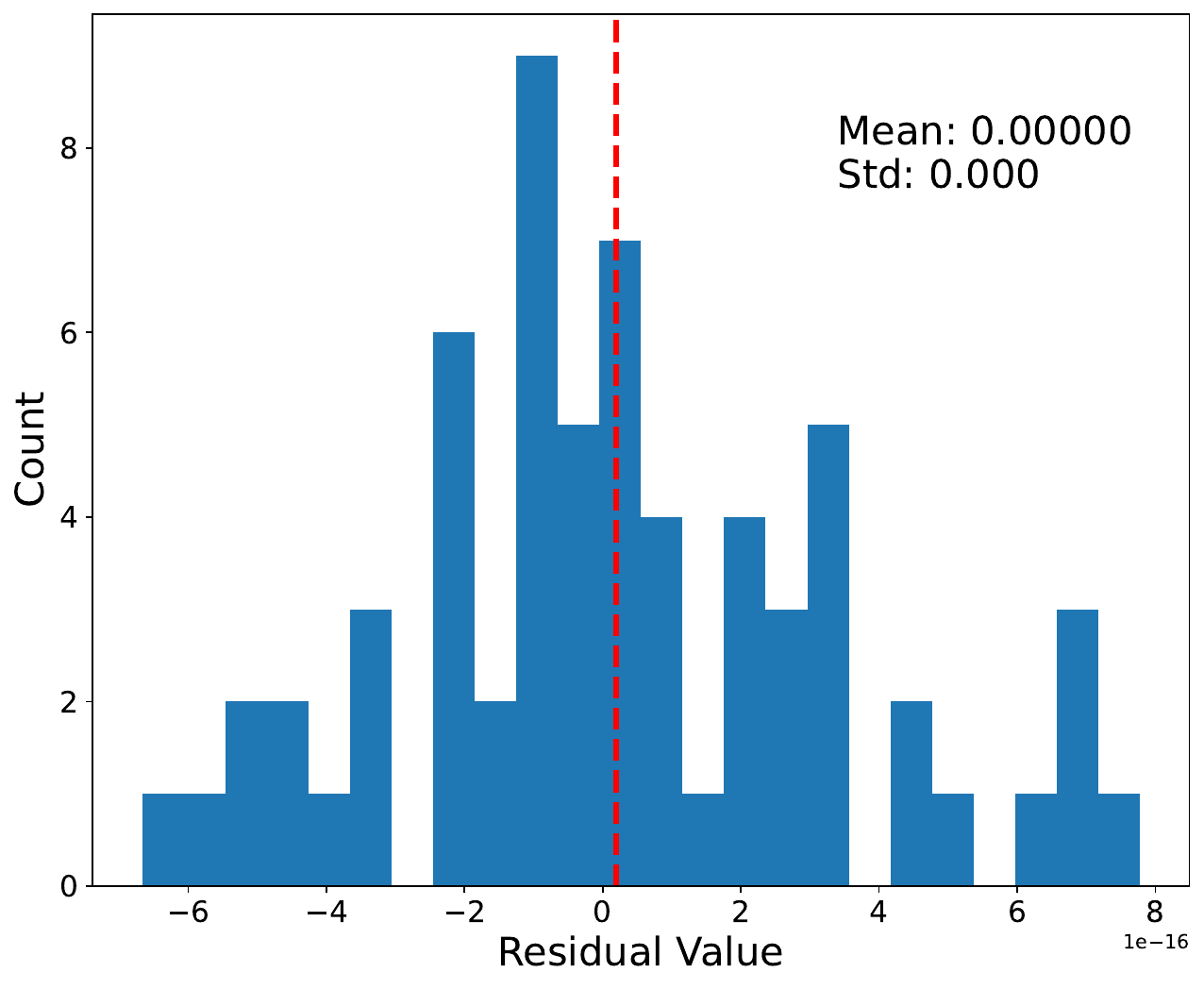}
        \caption{Reconstructed Sobel Filter EV residuals using statevector probabilities}
        \label{subfig:Ideal_Graph_res_statevector}
    \end{subfigure}
    \hfill
    \begin{subfigure}[t]{0.45\textwidth}
        \includegraphics[scale=.35]{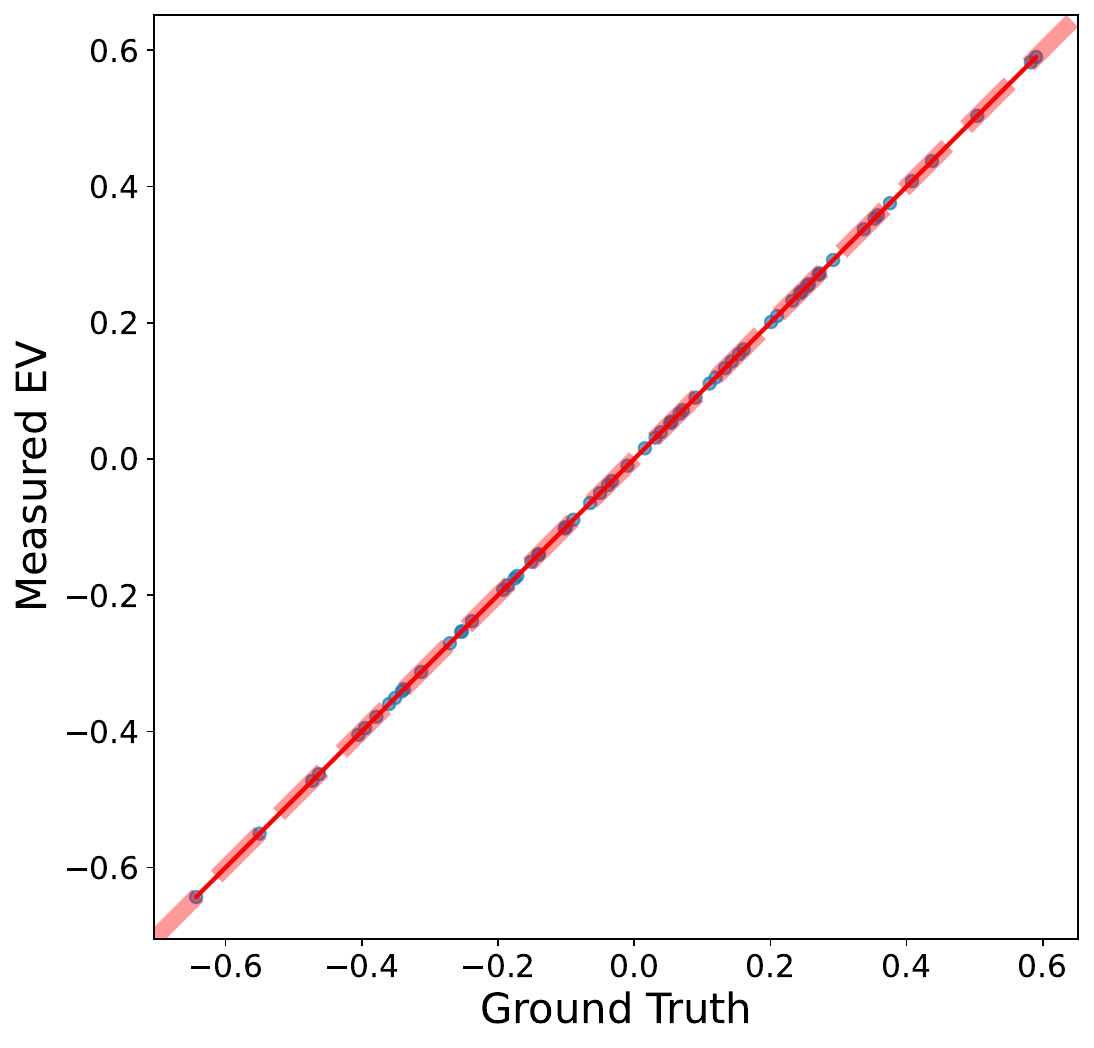}
        \caption{Reconstructed Sobel Filter EV measured vs. scaled-down ground truth using statevector probabilities}
        \label{subfig:Ideal_Graph_comparison_statevector}
    \end{subfigure}
    \vfill
    \begin{subfigure}[t]{0.45\textwidth}
        \includegraphics[scale=.35]{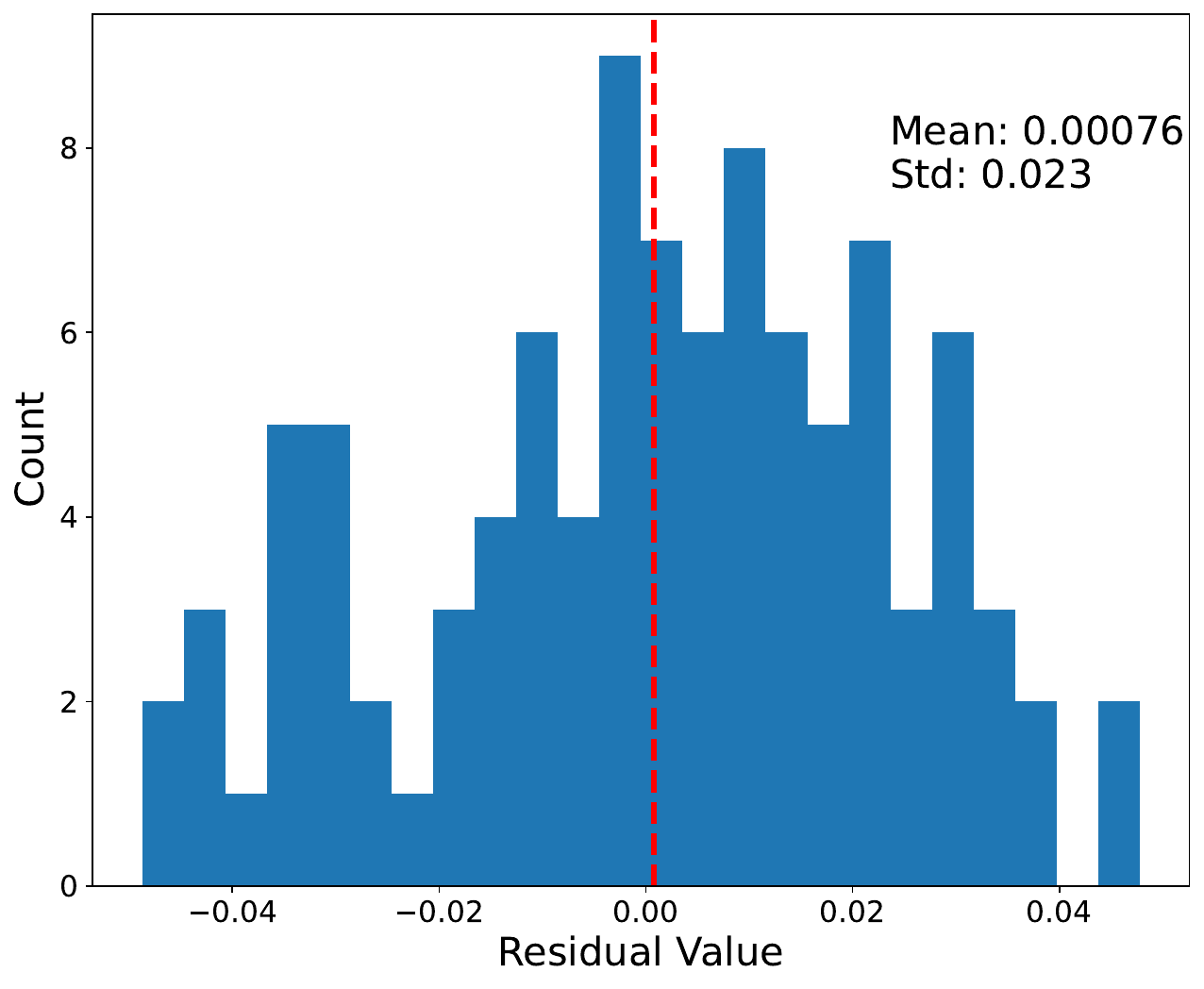}
        \caption{Reconstructed Sobel Filter EV residuals using simulated shots}
        \label{subfig:Ideal_Graph_res}
    \end{subfigure}
    \hfill
    \begin{subfigure}[t]{0.45\textwidth}
        \includegraphics[scale=.35]{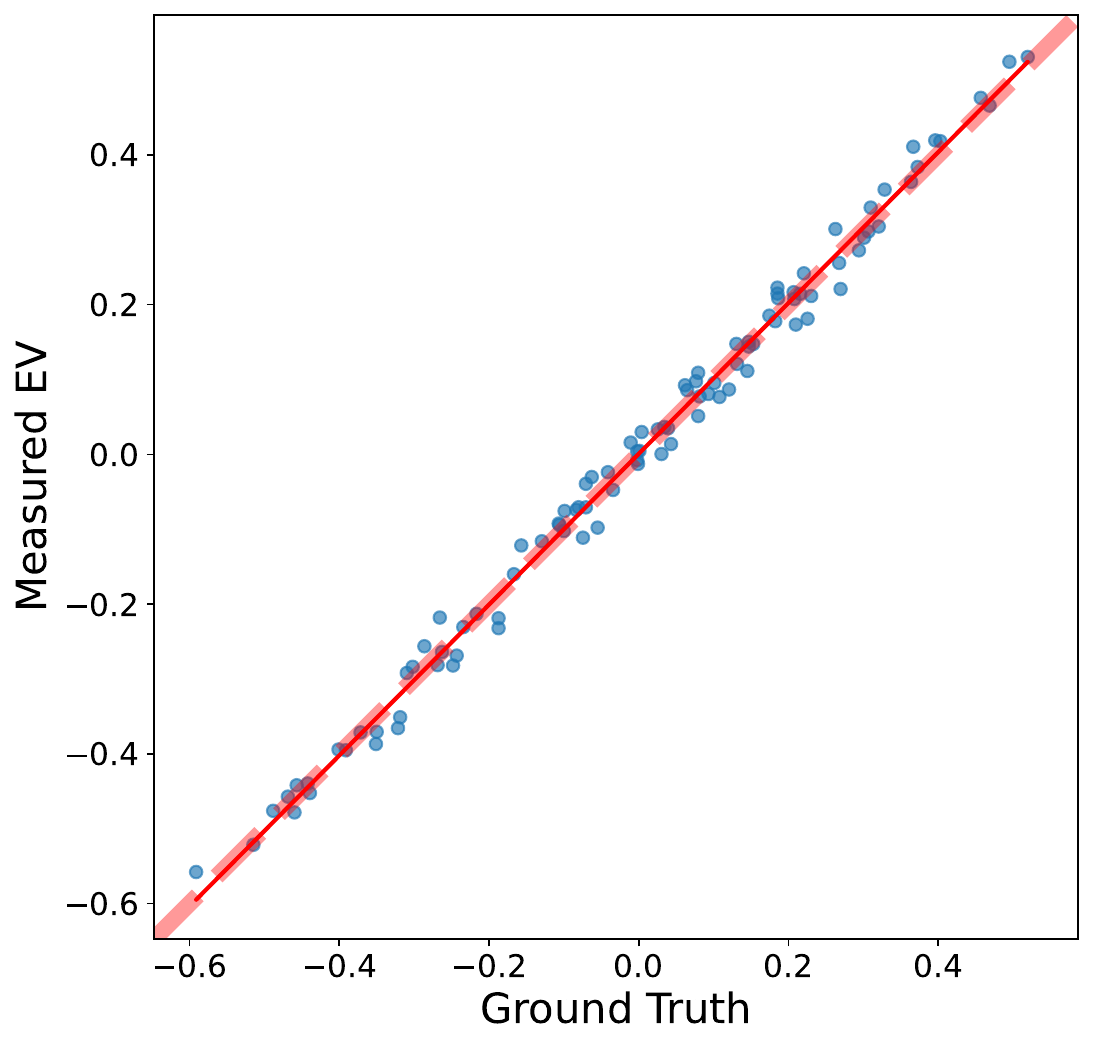}
        \caption{Reconstructed Sobel Filter EV measured vs. scaled-down ground truth using simulated shots}
        \label{subfig:Ideal_Graph_comparison}
    \end{subfigure}

    \caption{Examples of the analysis charts that were used to verify the effectiveness of the Sobel circuit implementation.  %
    }
    \label{fig:Ideal_Graphs}
\end{figure*}

This experiment verifies that the \texttt{MonSobel} circuit implements the
intended Sobel arithmetic in the absence of hardware noise. We executed the
full circuit and each individual \texttt{EHands} arithmetic sub-block on the ideal \texttt{qiskit-aer} statevector simulator and compared decoded outputs
against classically computed reference values. The classical values were scaled by $1/8$ to match the scaling reduction caused by the three sequential weighted summations used in the \texttt{MonSobel} circuit.

The verification covers the full set of \texttt{EHands} primitives implemented
in our codebase: the EVEN encode-decode round trip, the weighted-summation
block, the multiplication block, and the parity flip, together with the
assembled $G_x$ and $G_y$ circuits. The multiplication
primitive is not exercised by the main \texttt{MonSobel} pipeline but is
required for the squared-magnitude extension discussed
in~\Cref{sec:discussion}. The parity flip, in contrast, is used twice in each
gradient circuit (\Cref{sec:circuit_design}), and we also tested it on its own
within a sequence of weighted-sum blocks, where its presence affects the output. Individual block
outputs were measured with 2000 shots per circuit over 100 repetitions, and the
full $G_x$ and $G_y$ circuits with 2000 shots per pixel on randomized
$10{\times}10$ images with uniformly distributed values in $[-1,1]$. In every
case the residual mean was consistent with zero ($|\mu| \le 0.003$) and the
residual standard deviation matched the shot-noise floor
$1/\sqrt{2000} \approx 0.022$ to within $\pm 0.001$.

\Cref{fig:Ideal_Graphs} shows representative results from $G_x$ runs on randomized square images, with the first pair produced using a single circuit for an $8{\times}8$ image and the second created using 25 $2{\times}2$ tile circuits on a $10{\times}10$ image.  
\Cref{subfig:Ideal_Graph_res_statevector} and \Cref{subfig:Ideal_Graph_comparison_statevector} are produced by calculating EV directly from the statevector probabilities of the \texttt{MonSobel} circuit, which results in a residual mean and standard deviation both near 0, and a best-fit line with a slope of 1 passing through all values and the origin. The latter pair of graphs, which represents the results of the simulated circuit run, is also as expected, with the residual distribution (\Cref{subfig:Ideal_Graph_res}) having a standard deviation close to the shot-noise expectation and a mean near zero, and the scatter plot of decoded versus reference values (\Cref{subfig:Ideal_Graph_comparison}) showing correlation $\approx 1$ with a best-fit slope near unity, confirming that the simulated circuit reproduces the classical result up to shot noise.

\subsection{Experiment 2: Performance on IBM hardware}
\label{sec:Ex2}

\begin{figure*}[h!]\centering

    \begin{subfigure}[t]{0.45\textwidth}
        \includegraphics[scale=.35]{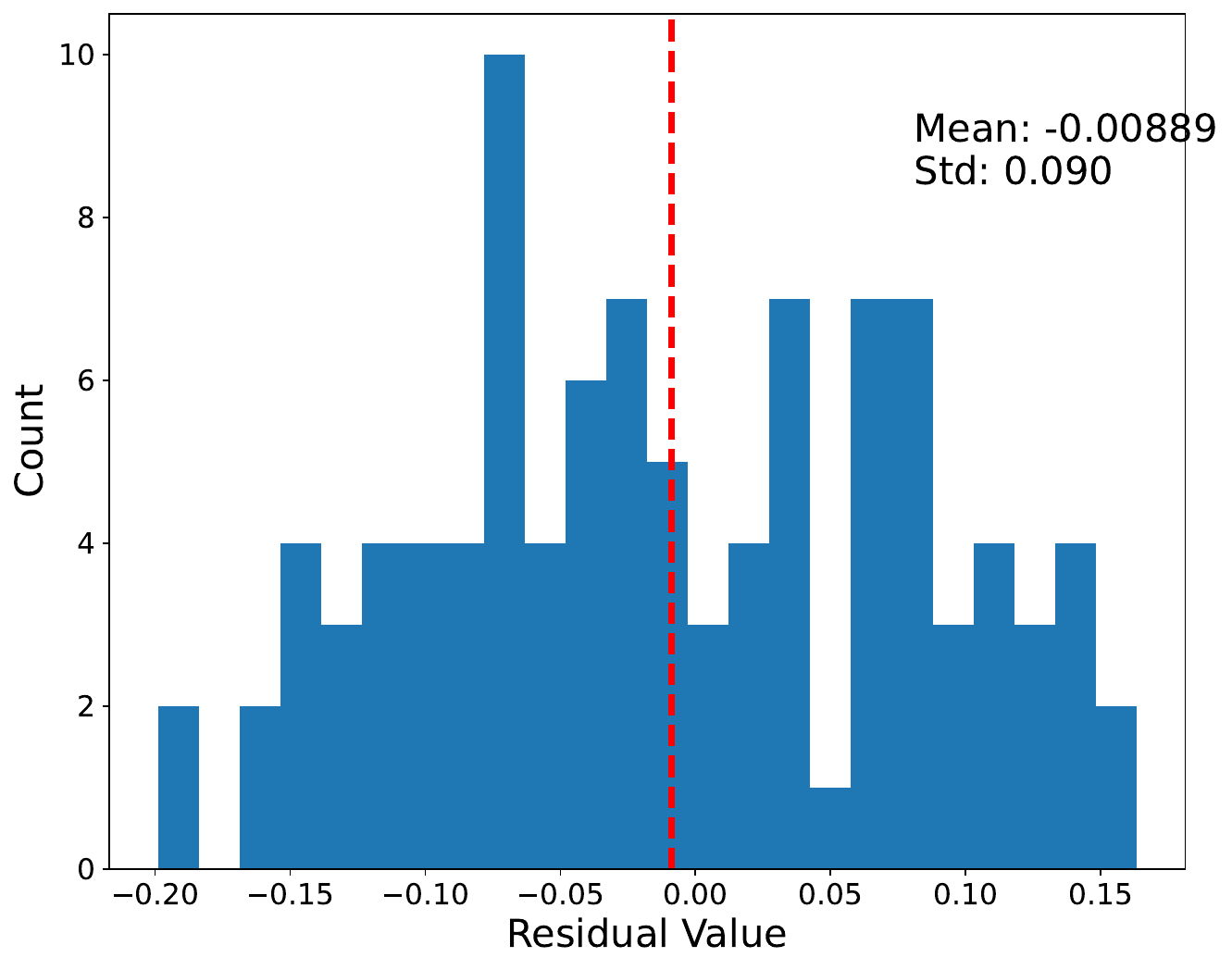}
        \caption{Uncalibrated residuals}
        \label{HW_precal_res}
    \end{subfigure}
    \hfill
    \begin{subfigure}[t]{0.45\textwidth}
        \includegraphics[ scale=.35]{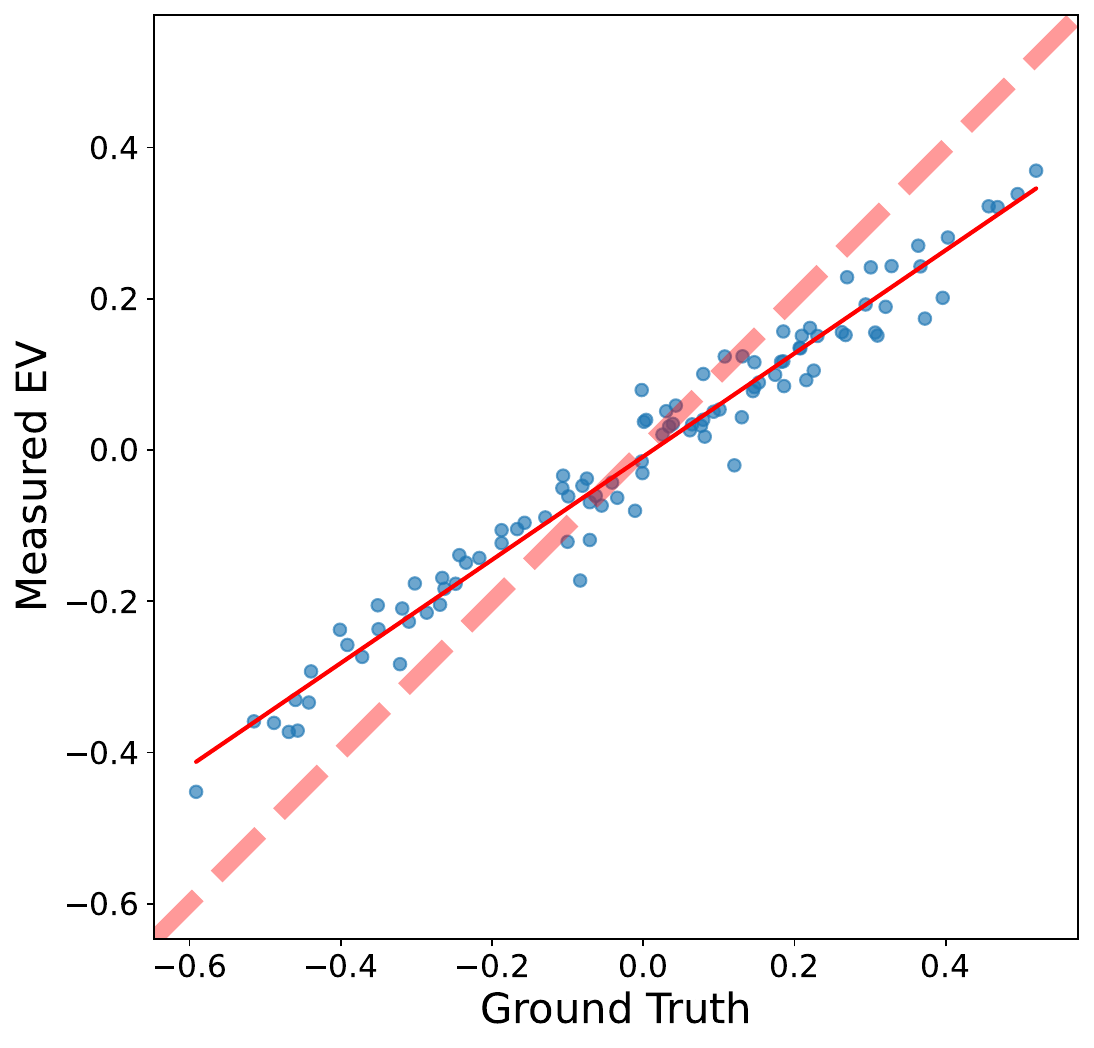}
        \caption{Uncalibrated value comparison}
        \label{HW_precal_comparison}
    \end{subfigure}
    \vspace{0cm}
    \begin{subfigure}[t]{0.45\textwidth}
        \includegraphics[scale=.35]{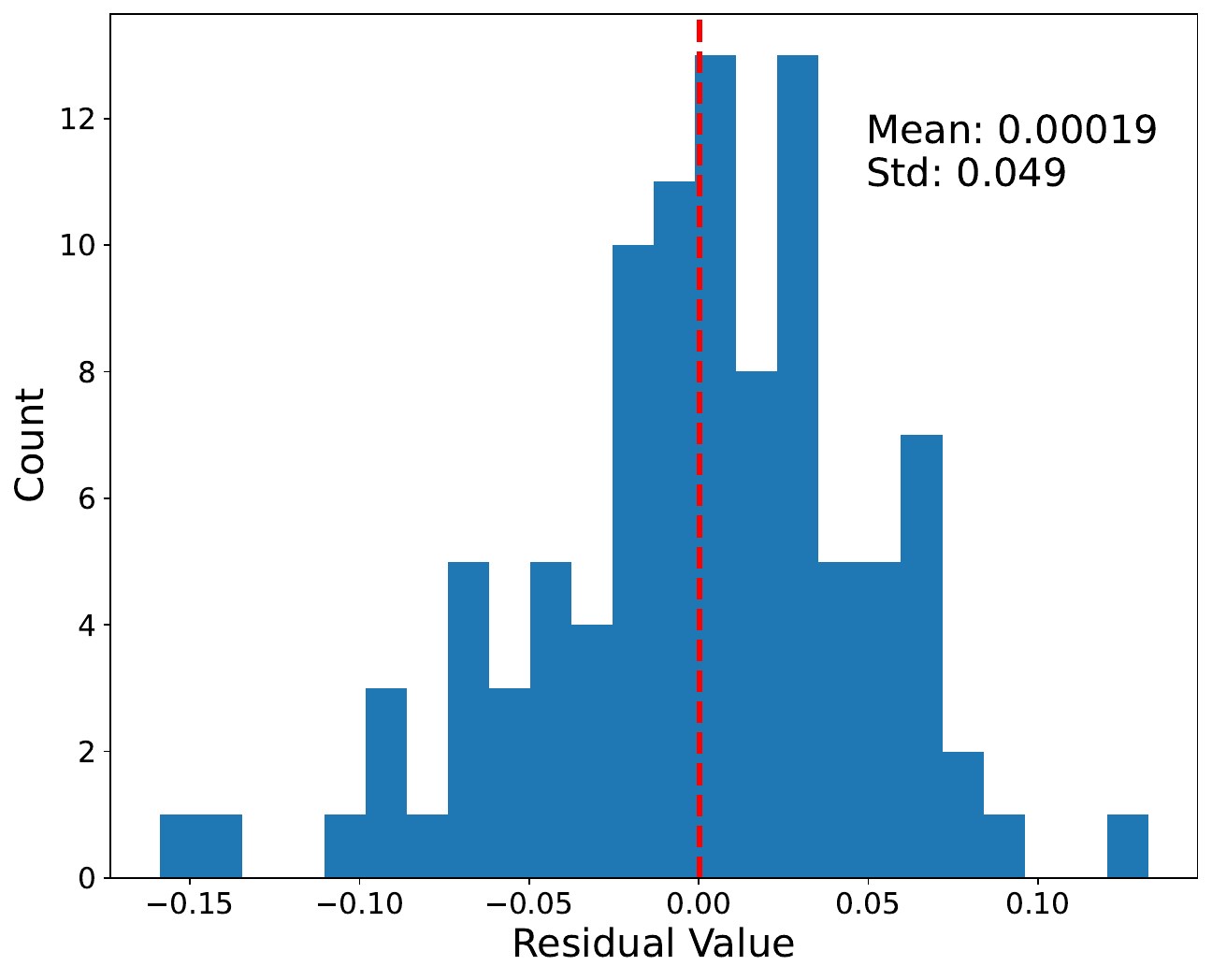}
        \caption{Calibrated residuals}
        \label{HW_cal_res}
    \end{subfigure}
    \hfill
    \begin{subfigure}[t]{0.45\textwidth}
        \includegraphics[scale=.35]{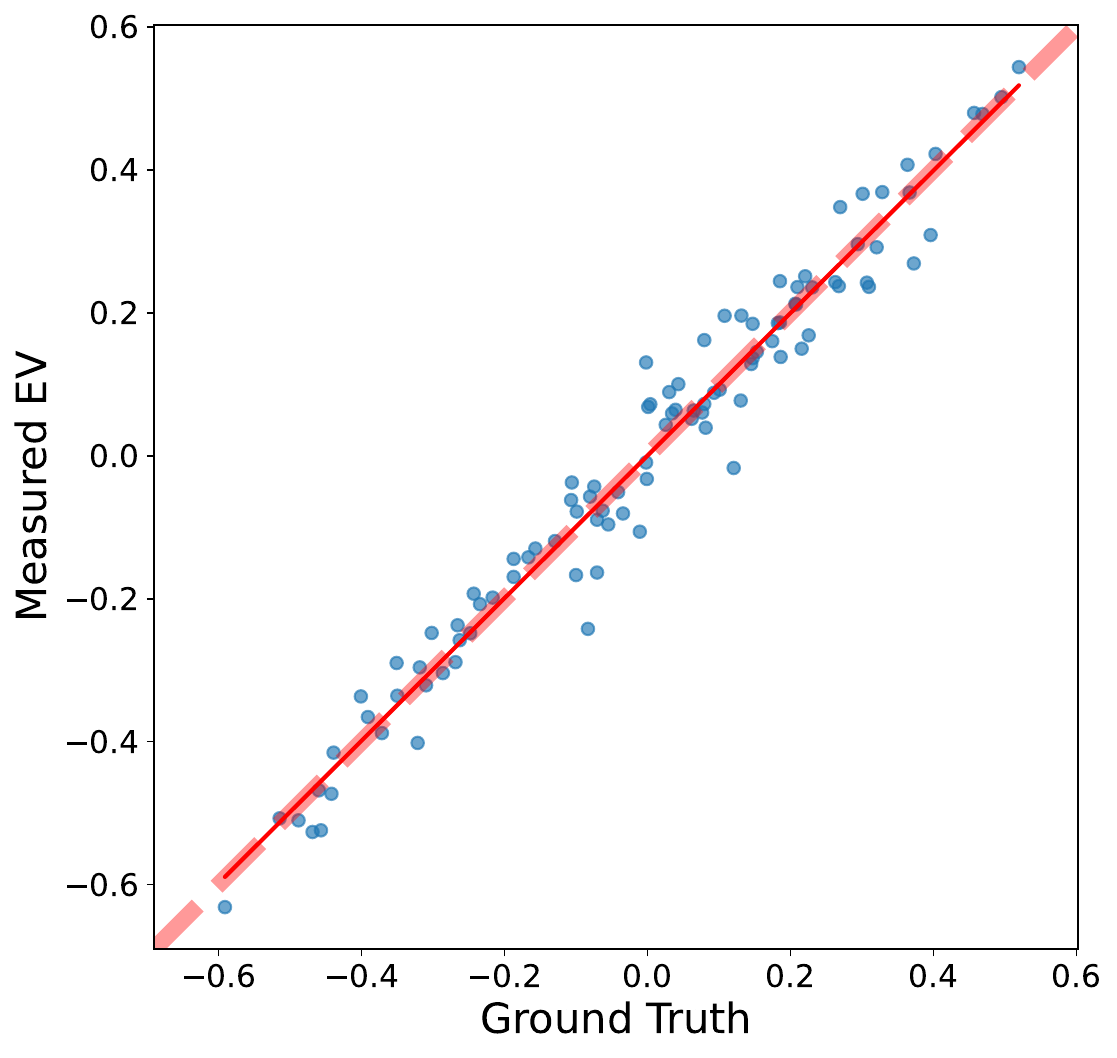}
        \caption{Calibrated value comparison}
        \label{HW_cal_comparison}
    \end{subfigure}

\caption{A comparison of output chart pairs before and after a scaling calibration on $2{\times}2$ tiles of a $10{\times}10$ randomized image on IBM Kingston (1000 shots per pixel, Pauli twirling depth $T = 20$). The dotted lines represent the ideal best-fit line, while the solid lines represent the actual best-fit lines for the value-comparison graphs. \Cref{HW_precal_res} and \Cref{HW_precal_comparison} use the raw $\mathrm{EV}$ values, whereas \Cref{HW_cal_res} and \Cref{HW_cal_comparison} use calibrated $\widehat{EV}$.}
\label{fig:HW_Graphs}
\end{figure*}

With circuit correctness established in~\Cref{sec:EX1}, we characterize \texttt{MonSobel}'s behavior on real hardware as a function of three controllable parameters: shot count, Pauli twirling depth, and tile size.

Before presenting the parameter sweeps, we describe the per-job output calibration applied to all hardware results. Pauli
twirling~\cite{wallman2016noise}, applied during transpilation, randomizes coherent over-rotation errors into stochastic noise that averages out across enough shots; this technique has been demonstrated to yield substantial fidelity improvements when applied to circuits running on superconducting quantum processors~\cite{hashim2021randomized}. Other established error mitigation techniques such as dynamical
decoupling~\cite{viola1999dynamical} and zero-noise extrapolation~\cite{temme2017error} are also commonly employed on NISQ hardware; we focus on Pauli twirling here because it provided
adequate mitigation for our circuits without the additional shot overhead or scheduling complexity required by the alternatives. What remains after twirling is a systematic bias in the decoded expectation values: residual hardware-specific imperfections (predominantly two-qubit gate errors) rescale the recovered
amplitudes by a constant factor that is stable across a single calibration cycle.
We correct for this bias with a per-job linear calibration performed on the encoded angles rather than directly on the decoded expectation values. For each pixel, the decoded value is first mapped back to its \texttt{EVEN} angle, $\theta = \arccos(\mathrm{EV})$. A least-squares fit of these reconstructed angles against the angles expected from the classical reference of the same image yields a slope $m$ and an intercept $b$, and all angles in the job are then corrected as $\hat{\theta} = (\theta - b)/m$, giving the calibrated values $\widehat{EV} = \cos\hat{\theta}$. Because the cosine is bounded, this inverse map cannot produce values outside $[-1,1]$, which is not guaranteed when a linear rescaling is applied directly to noisy expectation values. Note that the fit uses the ground truth of the same image being decoded; consequently, the calibration may absorb some of the legitimate signal, although this risk is reduced because only two parameters are fitted over many pixels. A more rigorous alternative, which we leave for future work, is to prepend a separate randomized calibration probe to each job. Finally, each job carries its own fit, since IBM devices are recalibrated frequently and a fit obtained from one job is not guaranteed to remain valid for later jobs on the same QPU.

\Cref{fig:HW_Graphs} illustrates the effect of this calibration on a $2{\times}2$-tile run of a $10{\times}10$ randomized image on IBM Kingston, with 1000 shots per pixel and Pauli twirling depth $T = 20$. Before calibration, the decoded values correlate strongly with the reference (\Cref{HW_precal_comparison}, $r \approx 0.98$)
but sit at a uniformly compressed scale (best-fit slope $\approx 0.68$), producing the wide residual distribution of~\Cref{HW_precal_res}, with a standard deviation of $\approx 0.090$. 
After calibration, the best-fit slope becomes $1$, the correlation is unchanged, and the residual standard deviation drops to $\approx 0.049$ (Figures~\ref{HW_cal_res} and~\ref{HW_cal_comparison}). This value remains above the ideal-simulation value of $\approx 0.03$ at 1000 shots per pixel (\Cref{S-tab:shot_sweep}), since the calibration corrects the systematic scale error but cannot remove the remaining stochastic hardware noise. Note that this run uses Pauli twirling. Without twirling, the calibration changes the $2{\times}2$ residual only slightly (\Cref{S-app:shot_sweep,S-app:twirling_sweep}), which is consistent with twirling converting part of the coherent, pixel-dependent error into a more uniform scale contraction that the fit can remove.

We note that this calibration is effective only when the underlying signal-to-noise ratio is reasonable; for circuits with substantially
degraded fidelity (the 4$\times$4 tile configurations on Marrakesh and Pittsburgh in this work), the fitted calibration can amplify
rather than reduce residual error.
\Cref{S-app:shot_sweep,S-app-cal_choice} report the uncalibrated and calibrated residuals side by side and discuss this boundary behavior; in the main text below, we present calibrated results throughout, with the understanding that the calibration reduces or leaves nearly unchanged the 2$\times$2 residuals, while the 4$\times$4 results illustrate its limit.

\subsubsection{Shot count} \label{sec:exp_Shots}

\texttt{EHands} decoding recovers each pixel's gradient value from the expectation value of the Pauli-$Z$ operator on the corresponding output qubit, estimated as the sample mean over a finite number of shots.
Decoded accuracy therefore improves as $1/\sqrt{N}$ with the shot count $N$, but shot count is also a constrained resource on shared NISQ hardware and drives total runtime. This experiment locates a working point that balances the two.

We swept $N \in \{250, 500, 1000, 2000, 4000\}$ shots per pixel on IBM Marrakesh, Kingston, and Pittsburgh on a randomized $10{\times}10$ test image, with both $2{\times}2$ and $4{\times}4$ tile sizes. All shot-count runs were performed without Pauli twirling; we examine its effect separately in~\Cref{sec:exp_RC}. The dual tile size also exposes how reconstruction quality scales with per-tile circuit size on each QPU.

\Cref{fig:Ex1&2plots}~(A) summarizes the residual standard deviation across all $5 \times 3 \times 2 = 30$ configurations. We make three observations: (i) 2$\times$2 tiles consistently outperform 4$\times$4 tiles by factors of two to five in residual standard deviation across all three QPUs. (ii) At 2$\times$2 tile size,
residuals decrease modestly with shot count up to about 1000 shots and then plateau. (iii) IBM Kingston outperforms Marrakesh and Pittsburgh by a small but consistent margin, though the relative ordering of Marrakesh and Pittsburgh is not clearly distinguished by these data. We use 1000 shots per pixel for the Pauli twirling experiment in~\Cref{sec:exp_RC} and the $64{\times}64$ demonstration in~\Cref{sec:exp_Jeep}.

\subsubsection{Pauli twirling depth} 
\label{sec:exp_RC}

This experiment characterizes how Pauli twirling depth $T$ affects reconstruction accuracy. We swept $T \in \{4, 8, 12, 16, 20\}$ on IBM Kingston with 1000 shots per pixel, using the same $2{\times}2$ and $4{\times}4$ setup as~\Cref{sec:exp_Shots}, plus a $T=0$ (untwirled) control for each tile size.

\begin{figure*}[h!]\centering

\includegraphics[, scale=.3]{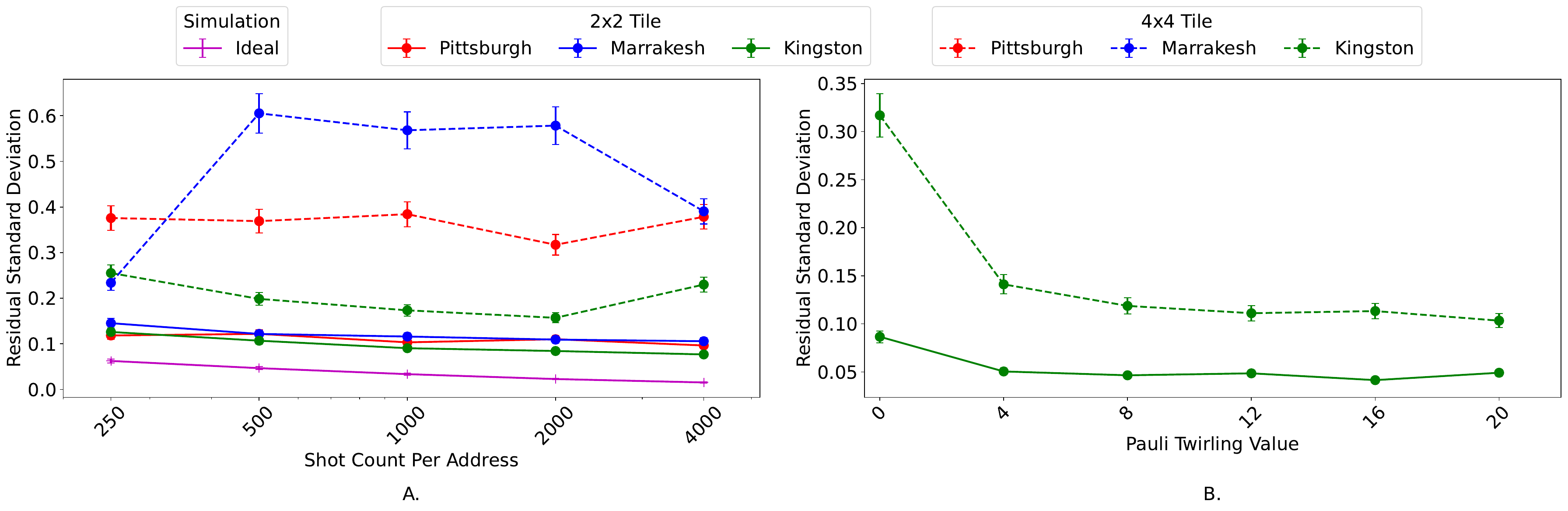}
\caption{(A) Residual standard deviation of $2{\times}2$ and $4{\times}4$ tile \texttt{MonSobel} circuits on an ideal simulation, IBM Marrakesh, IBM Kingston, and IBM Pittsburgh when testing on $10{\times}10$ randomized images without Pauli twirling. (B) Residual standard deviation of $2{\times}2$ and $4{\times}4$ tile \texttt{MonSobel} circuits at different Pauli twirling depths $T$ on IBM Kingston with 1000 shots per pixel. The values for this chart can be found in \Cref{S-tab:twirling_sweep}.}
\label{fig:Ex1&2plots}
\end{figure*}

\Cref{fig:Ex1&2plots}~(B) shows the residual standard deviation as a function of $T$. Enabling twirling at any depth substantially improves on the untwirled control, with the residual standard deviation falling by approximately $0.035$ in absolute terms (a roughly $40\%$ reduction) at $2{\times}2$ tile size. However, the improvement shows diminishing returns beyond $T = 4$. In particular, the $2{\times}2$ residual remains near $0.05$, while the $4{\times}4$ residual decreases more slowly, from $0.14$ at $T = 4$ to $0.10$ at $T = 20$. Because twirling depth does not affect per-shot runtime, we use $T = 20$ in~\Cref{sec:exp_Jeep} purely as the largest tested value at no additional cost.

\subsubsection{End-to-end edge detection on a $64{\times}64$ image}
\label{sec:exp_Jeep}

\begin{figure*}[h!]\centering
    \begin{subfigure}[t]{0.33\textwidth}
        \centering
        \includegraphics[trim={3cm 1cm 3cm 0cm}, scale=.4]{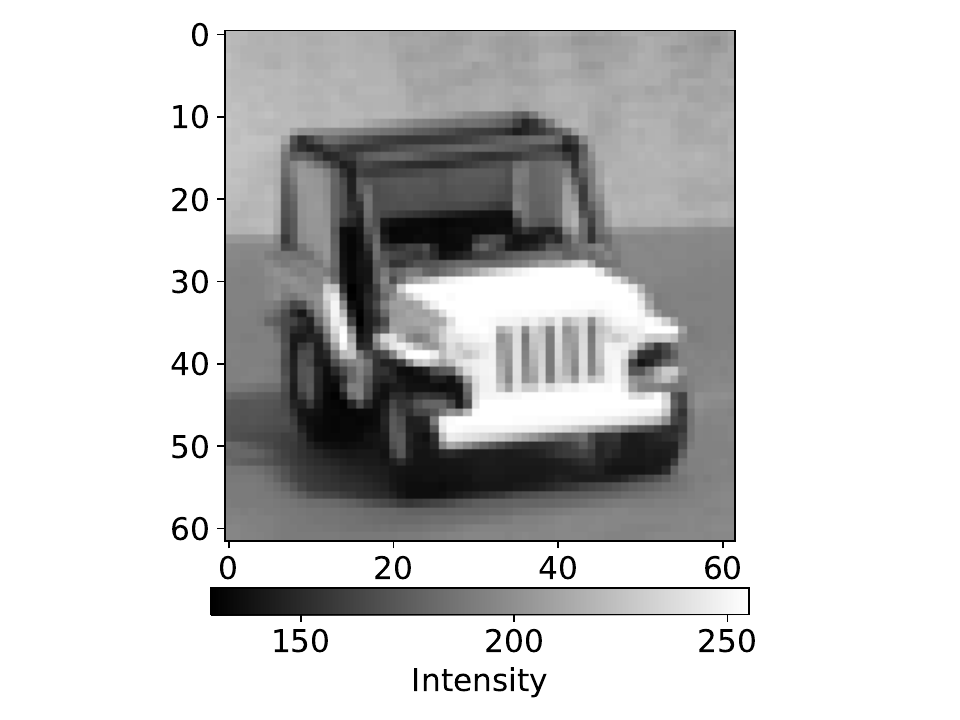}
        \caption{Input Image}
        \label{jeep_input}
    \end{subfigure}
    \hfill
    \begin{subfigure}[t]{0.31\textwidth}
        \centering
        \includegraphics[trim={3cm 1cm 3cm 2cm}, scale=.4]{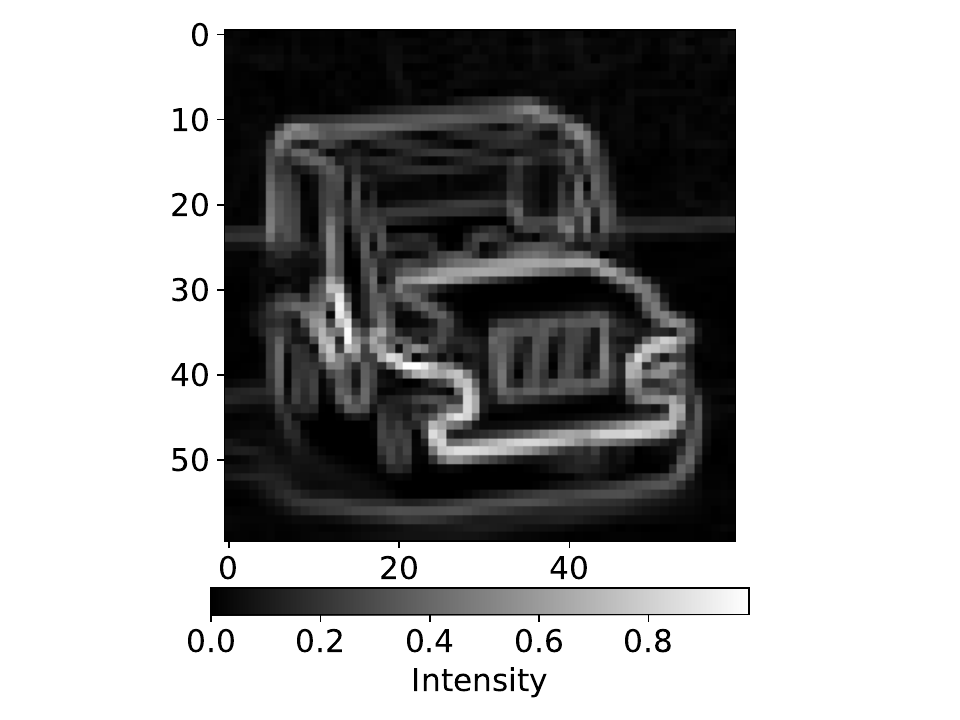}
        \caption{Classical Sobel}
        \label{jeep_classic}
    \end{subfigure}
    \hfill
    \begin{subfigure}[t]{0.33\textwidth}
        \centering
        \includegraphics[trim={3cm 1cm 3cm 0cm}, scale=.4]{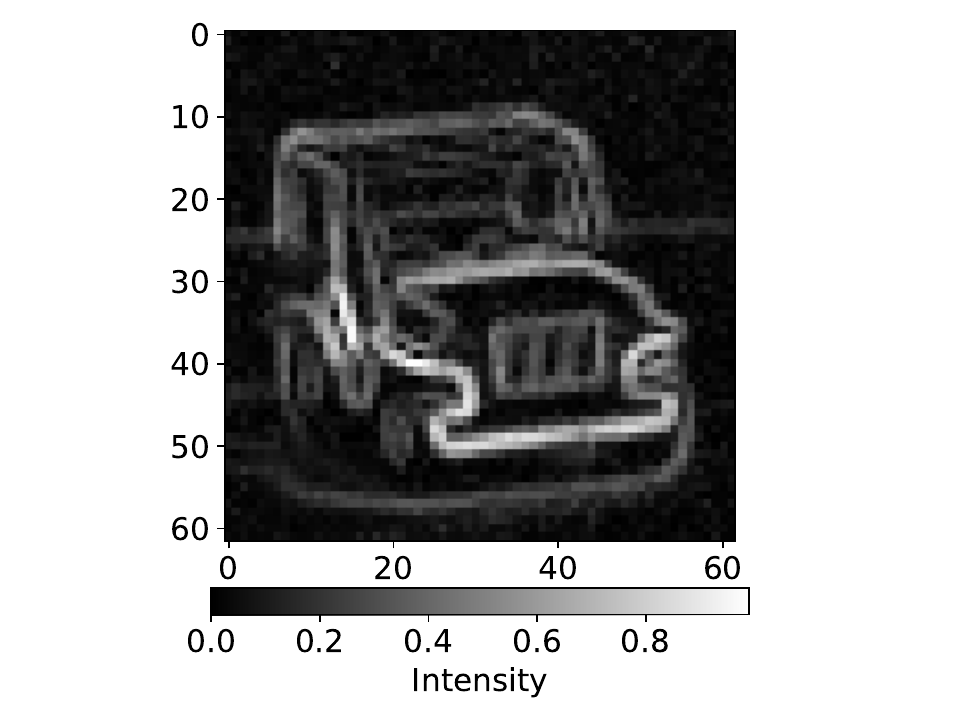}
        \caption{Ideal Simulation Sobel}
        \label{jeep_ideal}
    \end{subfigure}
    \medskip
    \begin{subfigure}[t]{0.33\textwidth}
        \centering
        \includegraphics[trim={3cm 1cm 3cm 0cm}, scale=.4]{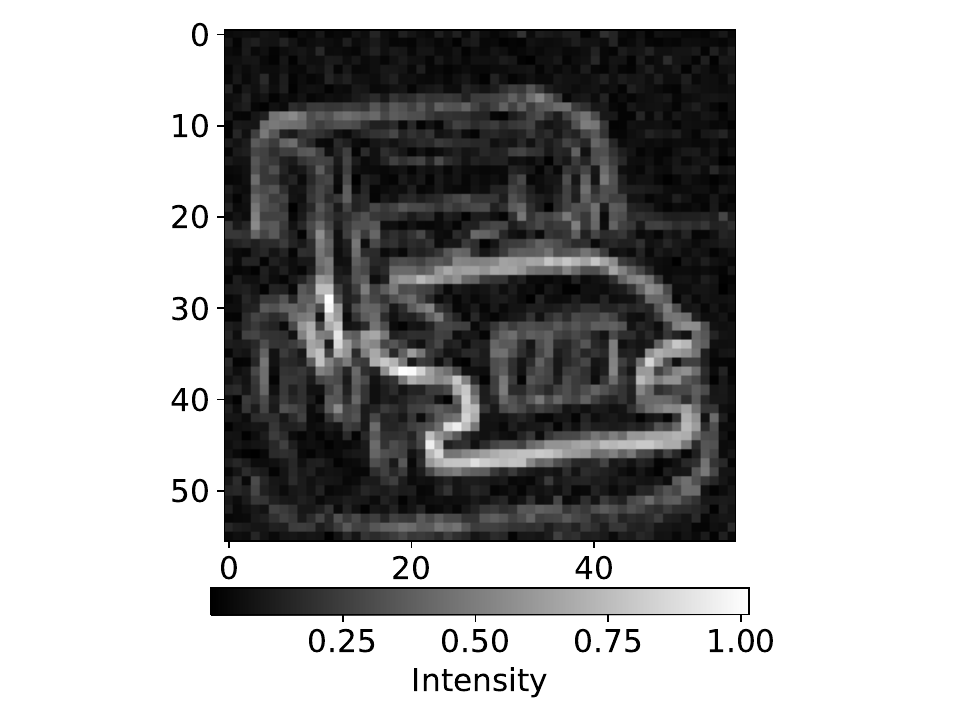}
        \caption{IBM Kingston $2{\times}2$ tiles}
        \label{jeep_2x2}
    \end{subfigure}
    \hspace{0.02\textwidth} %
    \begin{subfigure}[t]{0.33\textwidth}
        \centering
        \includegraphics[trim={3cm 1cm 3cm 0cm}, scale=.4]{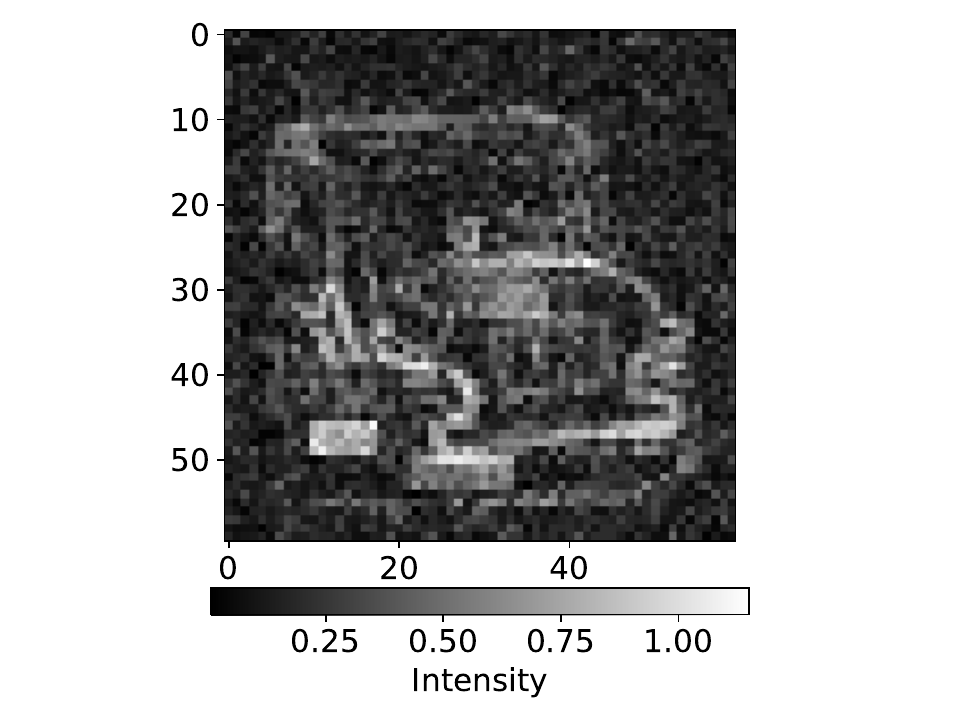}
        \caption{IBM Kingston $4{\times}4$ tiles}
        \label{jeep_4x4}
    \end{subfigure}
\caption{A $64{\times}64$ pixel input image with its classical Sobel output and \texttt{MonSobel} outputs from an ideal simulation and from $2{\times}2$ and $4{\times}4$ tile circuits on IBM Kingston.}
\label{fig:HW_Image_Comparisons}
\end{figure*}

Combining the parameter choices from the previous two experiments (1000 shots per pixel, IBM Kingston, and Pauli twirling depth $T = 20$), we ran \texttt{MonSobel} on a $64{\times}64$ grayscale test image~\cite{jeep_image} using both $2{\times}2$ and $4{\times}4$ tile sizes. We obtained the test image by cropping the original image and resizing it to $64{\times}64$ pixels; we then adjusted its contrast and brightness in Paint.NET to produce a high-contrast input. For each tile size we computed both gradients as separate jobs
and combined them into the final magnitude classically. Because IBM limited each job to 300 circuits at the time of the experiments, the 1024 $2{\times}2$ tiles of the $64{\times}64$ image were split across four pairs of $G_x$/$G_y$ jobs, one per $32{\times}32$ quadrant. To preserve correct boundary handling between quadrants, we offset each quadrant diagonally by one pixel toward the center of the image; consequently, the $2{\times}2$ reconstruction in \Cref{jeep_2x2} has two layers of padded values around the image boundary rather than one.
\Cref{fig:HW_Image_Comparisons} compares the input image, the ideal-simulation reference, and the two hardware reconstructions.

\begin{table}[htbp]
    \centering
    \caption{Residual standard deviation, best-fit slope, Pearson correlation coefficient, SSIM, and peak signal-to-noise ratio (PSNR) values of the ideal, $2{\times}2$ tiled hardware, and $4{\times}4$ tiled hardware \texttt{MonSobel} $\widehat{EV}$ outputs when compared to the fully classical ground truth output.}
    \label{tab:Jeep_64comparison_results}
    \resizebox{\columnwidth}{!}{%
    \begin{tabular}{lccccc}
        \toprule
        & \textbf{Residual Stdev.}
        & \textbf{Slope (EV)}
        & \textbf{Coeff. (EV)}
        & \textbf{SSIM}
        & \textbf{PSNR} \\
        \midrule

        Ideal $G_x$ 
        & 0.031 & 1.00 & 0.97 
        & \multirow{2}{*}{0.896} 
        & \multirow{2}{*}{29.79} \\

        Ideal $G_y$ 
        & 0.031 & 1.00 & 0.98 
        & & \\

        \midrule

        2$\times$2 $G_x$ 
        & 0.051 & 1.00 & 0.94 
        & \multirow{2}{*}{0.816} 
        & \multirow{2}{*}{24.40} \\

        2$\times$2 $G_y$ 
        & 0.056 & 1.00 & 0.95 
        & & \\

        \midrule

        4$\times$4 $G_x$ 
        & 0.165 & 1.00 & 0.66 
        & \multirow{2}{*}{0.407} 
        & \multirow{2}{*}{14.13} \\

        4$\times$4 $G_y$ 
        & 0.174 & 0.98 & 0.71 
        & & \\

        \bottomrule
    \end{tabular}%
    }
\end{table}

The $2{\times}2$ tile reconstruction (\Cref{jeep_2x2}) closely follows the ideal-simulation output (\Cref{jeep_ideal}) with an SSIM of $0.816$ and a PSNR of $24.4\,\mathrm{dB}$ against the classical Sobel output, compared with $0.896$ and $29.8\,\mathrm{dB}$ for the ideal simulation (\Cref{tab:Jeep_64comparison_results}). 
The $4{\times}4$ tile reconstruction (\Cref{jeep_4x4}) recovers a coarser approximation: the most pronounced edges remain visible, but fine detail is degraded relative to the $2{\times}2$ result, consistent with the higher per-circuit residuals observed in~\Cref{sec:exp_Shots}.

\section{Discussion}
\label{sec:discussion}

\subsection{Summary of findings}
\texttt{MonSobel} computes both the $G_x$ and $G_y$ Sobel gradients on current NISQ hardware with sufficient fidelity to reconstruct recognizable edge maps on $64{\times}64$ images, provided tile sizes are small enough to keep per-circuit depth tractable. The empirical sweeps in~\Cref{sec:Ex2} show that on the three Heron QPUs tested, $2{\times}2$ tiles outperform $4{\times}4$ tiles in reconstruction
accuracy, that Pauli twirling reduces residual standard deviation by about 40\% for $2{\times}2$ tiles and by more than half for $4{\times}4$ tiles, with smaller gains beyond $T = 4$, and that shot counts beyond 1000 per pixel yield diminishing returns.

\subsection{Relation to classical edge detection}
Note that, on current NISQ hardware, \texttt{MonSobel} does not offer a speed or accuracy advantage over the classical Sobel operator, which computes both gradients of an $N$-pixel image in $\mathcal{O}(N)$ operations with negligible error. In fact, the cost of \texttt{MonSobel} is dominated by state preparation and by the number of shots required to read out each pixel to a given precision. Therefore, the contribution of this work lies in the method: (1) it expresses a weighted image stencil as explicit, hardware-executable arithmetic on angle-encoded pixel values, which earlier quantum Sobel proposals left as a black-box unitary, (2) it provides a tiling scheme and a per-job calibration that make such stencils measurable on noisy hardware, and (3) it quantifies how shot count, tile size, and Pauli twirling bound the achievable accuracy. These elements become relevant when the filtered values feed a subsequent quantum computation rather than being read out, since the gradient is then available for all pixels of a tile within a single circuit, and they serve as building blocks for longer quantum image processing pipelines on fault-tolerant hardware.

\subsection{Limitations and scaling}

The current implementation computes each gradient with a separate quantum job and combines them classically.
The \texttt{EHands} protocol supports the arithmetic chain up to and including the squared magnitude $G_x^2 + G_y^2$, but every additional weighted-summation layer halves the magnitude of the encoded expectation value, and the multiplication blocks required for squaring compress it further.
Recovering each pixel from a smaller expectation value requires proportionally more shots to maintain a fixed signal-to-noise ratio, and shot count is the dominant cost for any angle-encoding pipeline.
On fault-tolerant hardware, the natural extension is therefore to enlarge the tile size (ideally to the full image) rather than to move more of the magnitude calculation onto the circuit, so that the fixed shot budget is spent on larger problems rather than on deeper arithmetic.

\subsection{Conclusion}

In this work, we presented \texttt{MonSobel}, which combines \texttt{QCrank} encoding of shifted images, an explicit \texttt{EHands} weighted-summation circuit, and shifted-image tiling to compute the weighted $3{\times}3$ Sobel kernel on superconducting QPUs, to our knowledge for the first time.
\texttt{MonSobel} enables Sobel edge detection on current NISQ-era QPUs, producing reconstructions that approach the ideal-simulation reference at modest tile sizes (an SSIM of $0.82$ versus $0.90$ for the $64{\times}64$ test image with $2{\times}2$ tiles).
Moreover, its design can serve as a template for other stencil computations, since substituting different \texttt{EHands} arithmetic and adjusting the number of data sequences yields quantum-assisted versions of these operators with minimal structural change. For example, a two-pixel difference operator needs only two data sequences and a single \texttt{EHands} weighted-summation block, whereas larger operators such as the Laplacian of Gaussian~\cite{yuan2024quantum} require more sequences and deeper arithmetic but follow the same structure.
As fault-tolerant hardware emerges, the most natural way to scale this template is to grow the tile rather than the arithmetic depth, exploiting per-pixel parallelism over larger images while keeping each circuit's shot budget within reach.

\appendices
\crefalias{section}{appendix}
\crefalias{subsection}{subappendix}
\crefalias{subsubsection}{subappendix}
\renewcommand{\thesubsection}{\thesection.\arabic{subsection}}
\renewcommand{\thesubsectiondis}{\thesection.\arabic{subsection}}
\section{Calibration Procedure}
\label{S-app:calibration}

This section details the operational aspects of the hardware calibration procedure summarized in \Cref{sec:Ex2}.

\subsection{Calibration probe image}

The current implementation derives the calibration from a least-squares fit on the same image being decoded. This is a known limitation that risks the calibration absorbing legitimate signal, but it is mitigated in practice because only two parameters (the slope and the intercept) are fitted over many pixels. A more rigorous approach prepends a separate randomized calibration probe to each job submission, which we plan to implement in future work.

\subsection{Angle calibration fit}
\label{S-app:scale_fit}

The calibration is performed on angle values rather than directly on decoded
expectation values. For each pixel, the decoded expectation value $\mathrm{EV}$ is
converted to the corresponding EVEN angle
\begin{equation}
\theta = \arccos(\mathrm{EV}),
\end{equation}
consistent with the EVEN convention of \Cref{sec:even}, in which a value
$v \in [-1,1]$ is stored as $\theta = \arccos(v)$ and recovered as $\langle Z \rangle = \cos\theta = v$. 
A least-squares fit of the reconstructed
angles against the expected angles yields a slope $m$ and intercept $b$, and all angles are corrected as $\hat{\theta} = (\theta - b)/m$. The calibrated expectation values are then recovered as
\begin{equation}
\widehat{EV} = \cos\hat{\theta}.
\end{equation}
Because the cosine is bounded on $[-1,1]$ for any real $\hat{\theta}$, this
inverse map cannot produce unphysical values, which is the property motivating
the choice of angle calibration in~\Cref{S-app-cal_choice}.

\subsection{Calibration cycle and validity window}

Each \texttt{MonSobel} job carries its own calibration derived from the least-squares fit described in \Cref{sec:Ex2}; we do not attempt to apply a calibration measured from one job to subsequent jobs. This per-job approach trades some classical post-processing overhead for robustness against IBM's continuous device recalibration: hardware properties such as two-qubit gate fidelities and readout
asymmetries fluctuate at sub-hour timescales, and a calibration derived from one job is not guaranteed to remain valid for later jobs on the same QPU. Within an experimental batch we additionally schedule related jobs in close temporal proximity to reduce between-job drift, with the operational details described in
~\Cref{S-app:job_submission}.

\subsection{Job submission practices}
\label{S-app:job_submission}

Two operational practices governed how \texttt{MonSobel} jobs were submitted in this work: \emph{within-experiment proximity}, which groups jobs of a single experiment close together in time, and
\emph{cross-QPU parallelism}, which submits to multiple QPUs simultaneously when comparing across devices.

\paragraph{Within-experiment proximity}
On current IBM QPUs, each qubit's error rate can change with each recalibration. To reduce the risk of additional variability caused by differing performance across calibration cycles, we scheduled jobs for each experiment to stay within the same cycle. All jobs were executed in quick succession during windows when fewer than 10 jobs were already in the queue for the target QPU. If a batch of jobs took longer than a day to execute, we canceled the remaining jobs and resubmitted the full batch during another low-traffic window. Within a given QPU, experiments from different parameter sweeps (e.g., shot count and Pauli twirling) were spread over separate days to reduce the need for resubmissions.

\paragraph{Cross-QPU parallelism}
For experiments that compared performance across QPUs (\Cref{sec:exp_Shots}), jobs for each QPU were submitted simultaneously when their respective job queues were low.

\paragraph{$64{\times}64$ image submission}
The 2$\times$2 tile jobs for the end-to-end demonstration (\Cref{sec:exp_Jeep}) could not be executed in a single pair of $G_x$ and $G_y$ batch jobs: at the time of the experiments, IBM imposed a limit of 300 circuits per job. The 64$\times$64 image used in the
experiment requires 1024 2$\times$2 tiles, so the experiment was spread across four pairs of batch jobs, each computing $G_x$ and $G_y$ for one image quadrant. To preserve correct boundary handling between adjacent quadrants, each $32{\times}32$ quadrant was offset
diagonally by one pixel toward the center of the full image. As a consequence, the reconstruction in \Cref{jeep_2x2} has two layers of padded values around the image boundaries rather
than one.

\section{EHands Weighted-Summation Derivation}
\label{S-app:ehands}

This section derives~\Cref{form:Sobel_Circ_Calc} layer by layer,
showing how the three weighted-summation blocks of the \texttt{EHands} subcircuit in \Cref{fig:Sobel_Circ} combine the six data-qubit values $d_0, \ldots, d_5$ into the encoded gradient $S_5 = G/8$. The derivation makes the constant $1/8$ scaling factor explicit and supplies the rule used in \Cref{sec:discussion} when reasoning
about extensions to deeper arithmetic.

\subsection{Two \texttt{EHands} primitives}

The \texttt{MonSobel} circuit uses two of the four arithmetic primitives defined by the \texttt{EHands} protocol~\cite{ehands}: the
weighted-sum operator $\Sigma_w$ and the negation operator. A third primitive, the parity flip, is also present in the circuit but does not contribute to the algebraic result and is treated separately
at the end of this subsection.

The \emph{weighted-sum} block $\Sigma_w$ takes two angle-encoded inputs $a$ and $b$ and produces the encoded value $w\, a + (1 - w)\, b$ on its output qubit. Internally,
$\Sigma_w$ consists of a $CNOT$ gate together with $R_y$ rotations parameterized by $\alpha = \arccos(1 - 2w)$; the gate-level
construction is given in~\cite{ehands}. \texttt{MonSobel} uses $\Sigma_{1/2}$ throughout, for which $\alpha = \pi/2$ and the output is the unweighted average $(a + b)/2$.

The \emph{negation} primitive is implemented by a Pauli-$X$ gate applied to a data qubit before its value enters a summation block. To
see why, recall that the \texttt{EVEN} scheme stores a value $v \in [-1, 1]$ in the state $\ket{\psi_v} = \cos(\theta/2)\ket{0} + \sin(\theta/2)\ket{1}$ with $v = \langle Z \rangle = \cos\theta$. Applying $X$ produces
$\sin(\theta/2)\ket{0} + \cos(\theta/2)\ket{1}$, on which $\langle Z \rangle = -\cos\theta = -v$. Two such negations are visible in \Cref{fig:Sobel_Circ}: one on the $d_1$ input to the first-layer block (producing $d_0 - d_1$) and one on the $S_3$
output before the second-layer block (producing $S_2 - S_3$).

The \emph{parity flip} primitive is needed whenever two summation operators are cascaded, because the chained $\Sigma_w$ operations introduce imaginary phase contributions in the intermediate state
that would otherwise corrupt the final expectation value. Each parity flip is implemented by an ancilla qubit prepared in $\ket{+}$ via a Hadamard gate, together with two controlled-$Z$ gates~\cite{ehands}. \texttt{MonSobel} cascades the layer-2 sum on
top of two layer-1 outputs and the layer-3 sum on top of one layer-1 and one layer-2 output, requiring two parity flips; the corresponding ancillas $\mathrm{anc}_0$ and $\mathrm{anc}_1$ appear at the top of~\Cref{fig:Sobel_Circ}. Because the parity-flip operator cancels phase contributions rather than contributing to the algebraic result, it does not appear in the following derivation.

\subsection{Layer-by-layer derivation}
\label{S-app:ehands_layers}

\paragraph{Layer 1: three parallel summations.}
The first layer combines the six data qubits in three independent pairs:
\begin{align}
S_1 &= \tfrac{1}{2}(d_0 - d_1) = \tfrac{d_0 - d_1}{2}, \\
S_2 &= \tfrac{1}{2}(d_2 + d_3) = \tfrac{d_2 + d_3}{2}, \\
S_3 &= \tfrac{1}{2}(d_4 + d_5) = \tfrac{d_4 + d_5}{2}.
\end{align}
The three blocks act on disjoint inputs and execute in parallel.

\paragraph{Layer 2: combining $S_2$ and $S_3$.}
The second layer applies a single weighted summation to $S_2$ and the negated $S_3$:
\begin{align}
S_4 &= \tfrac{1}{2}(S_2 - S_3) \nonumber \\
    &= \tfrac{1}{2}\!\left( \tfrac{d_2 + d_3}{2}
                          - \tfrac{d_4 + d_5}{2} \right)
     = \tfrac{d_2 + d_3 - d_4 - d_5}{4}.
\end{align}

\paragraph{Layer 3: producing $S_5$.}
The third layer combines $S_1$ and $S_4$:
\begin{align}
S_5 &= \tfrac{1}{2}(S_1 + S_4) \nonumber \\
    &= \tfrac{1}{2}\!\left( \tfrac{d_0 - d_1}{2}
                          + \tfrac{d_2 + d_3 - d_4 - d_5}{4} \right)
     \nonumber \\
    &= \tfrac{2 d_0 - 2 d_1 + d_2 + d_3 - d_4 - d_5}{8}.
\end{align}
$S_5$ is the encoded value recovered by measuring the Pauli-$Z$ expectation value at the output qubit at the end of the circuit
(\Cref{fig:Sobel_Circ}).

\subsection{Mapping to the Sobel kernel}

The numerator of $S_5$ assigns coefficients
\[
(d_0, d_1, d_2, d_3, d_4, d_5) \mapsto (+2, -2, +1, +1, -1, -1).
\]
Compared with~\Cref{fig:sobel_kernels}, these are exactly the non-zero entries of the $G_x$ Sobel kernel under the position-to-qubit mapping shown on the left of that figure. The encoded value $S_5$ is therefore the $G_x$ gradient scaled by a constant factor of $1/8$:
\begin{equation}
G_x = 8 \, S_5.
\end{equation}
The classical post-processing pipeline (\Cref{fig:OverviewDiagram}) recovers $G_x$ from the decoded $S_5$ by undoing this $1/8$ rescaling.

The same circuit computes $G_y$ with no algebraic change. As shown in \Cref{fig:sobel_kernels}, the $G_y$ kernel uses the same set of non-zero coefficients $\{+2, -2, +1, +1, -1, -1\}$ but assigned to different spatial positions: $d_0$ now labels the bottom neighbor (rather than the right neighbor), $d_1$ the top neighbor (rather than the left neighbor), and so on. The remapping is implemented during preprocessing (\Cref{sec:preprocessing}) by binding a different set of shifted images to the \texttt{QCrank} data sequences for the
$G_y$ job. The \texttt{EHands} subcircuit itself is reused verbatim.

\subsection{Scaling rule for deeper circuits}

Each $\Sigma_{1/2}$ block produces an output whose magnitude is at most $\tfrac{1}{2}(|a| + |b|)$. A cascaded chain of $\Sigma_{1/2}$
blocks of depth $L$ along the deepest path therefore attenuates the encoded value by a factor on the order of $1/2^L$. For \texttt{MonSobel}'s three-layer chain, this yields the $1/8$ overall normalization factor present in $S_5$ (\Cref{form:Sobel_Circ_Calc}).

Extending the circuit to compute the squared magnitude $G_x^2 + G_y^2$ in a single job, as discussed in \Cref{sec:discussion}, requires additional \texttt{EHands} structure: a multiplication block to square the gradient for each of $G_x$ and $G_y$, and a final summation layer to add the two squared values. The \texttt{EHands} multiplication operator stores the product
$x_0 x_1$ on its output qubit~\cite{ehands}; since both inputs lie in $[-1, 1]$, the product is at most as large in magnitude as either input, so each multiplication further attenuates the encoded value.

The statistical cost of estimating an angle-encoded expectation value $\langle Z \rangle$ from $N$ shots is captured by the standard error $\sqrt{(1 - \langle Z \rangle^2) / N}$; holding the ratio of standard error to signal fixed therefore requires $N$ to scale as $1/|\langle Z \rangle|^2$. The \texttt{EHands} paper~\cite{ehands} characterizes this scaling explicitly for polynomial chains,
reporting an overall shot-count requirement of $\mathcal{O}(d^2)$ for degree-$d$ polynomials, corresponding to the $\mathcal{O}(1/d)$ signal attenuation. This quadratic shot-count scaling is the
quantitative basis for the design choice articulated in \Cref{sec:discussion}: at fixed shot budget per pixel, scaling
\texttt{MonSobel} on future hardware is more efficient by growing the tile size, which adds no arithmetic depth, than by pushing the
magnitude calculation onto the circuit.

\section{Shifted-Image Construction}
\label{S-app:shifted}

This section specifies how the six shifted images consumed by the \texttt{QCrank} data sequences are constructed from a single input image, and how image-boundary pixels are handled.

\subsection{Shift map and sequence binding}
\label{S-app:shift_map}

\begin{figure}[h!]\centering

\includegraphics[, scale=.245]{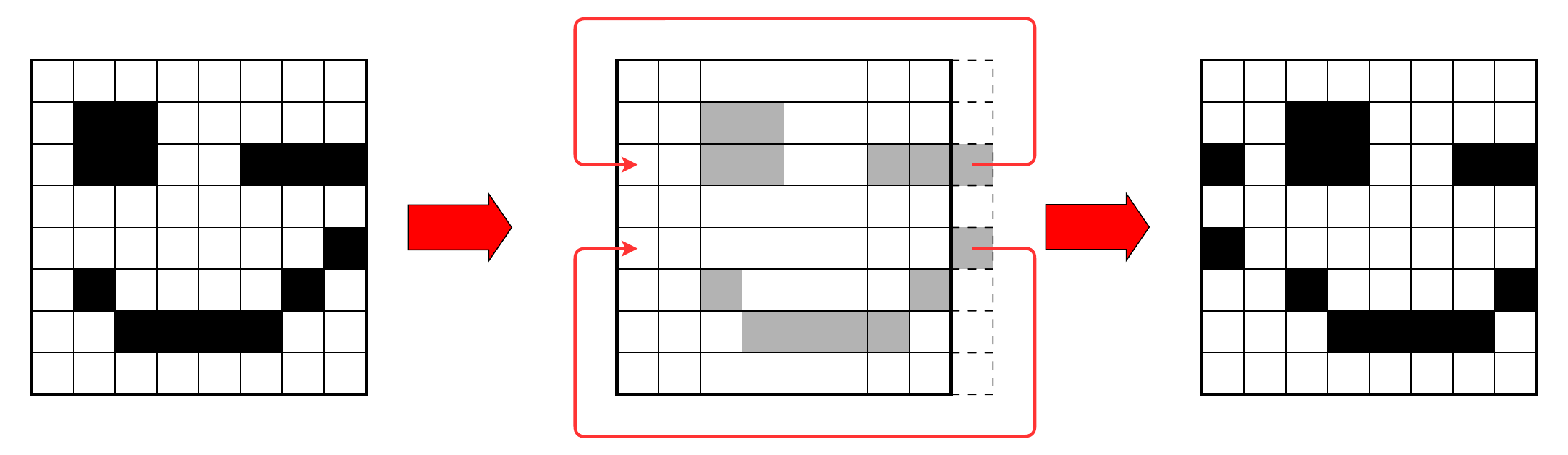}
\caption{A roll operation that moves all values 1 address to the right. Note that boundary values pushed out of the image are wrapped back around to the other side of the image.}
\label{S-fig:rollex}
\end{figure}

Each shifted image $I^{(k)}$ is obtained from the input image $I$ by
a discrete shift that brings one of the six non-zero Sobel kernel
positions to the target pixel's own $(i,j)$ index. This was achieved trivially with roll operations. 
An example of a roll right operation used to obtain each pixel's left neighbor is shown in \Cref{S-fig:rollex}. 

\Cref{S-tab:channel_mapping} gives the binding of data qubits $d_0,\ldots,d_5$ to neighbor positions and Sobel coefficients for both gradients. The same six data qubits are reused for $G_x$ and $G_y$; only the binding of shifted images to sequences changes
between jobs.

\begin{table}[t]
\centering
\caption{Mapping of data qubits to neighbor positions and Sobel
coefficients. The $G_x$ and $G_y$ jobs reuse the same circuit and
data-sequence structure; only the bound shifted images change.}
\label{S-tab:channel_mapping}
\begin{tabular}{@{}clll@{}}
\toprule
$k$ & Neighbor ($G_x$) & Neighbor ($G_y$) & Coefficient \\
\midrule
0 & Right       & Down       & $+2$ \\
1 & Left        & Up         & $-2$ \\
2 & DownRight   & DownRight  & $+1$ \\
3 & UpRight     & DownLeft   & $+1$ \\
4 & DownLeft    & UpRight    & $-1$ \\
5 & UpLeft      & UpLeft     & $-1$ \\
\bottomrule
\end{tabular}
\end{table}

\subsection{Boundary handling}
\label{S-app:boundary}

Two distinct boundary concerns arise in \texttt{MonSobel}: the behavior of shifted images at image edges and the behavior of tiling at tile-internal boundaries. We address them separately.

\paragraph{Image-edge pixels}
Because \texttt{numpy.roll} wraps values around the array boundary, the shifted image at edge pixels carries values from the opposite side of the image rather than padded values. We retain rather than discard these edge pixels in the $10{\times}10$ random-image tests, so that residual statistics are computed over all pixels. To allow fair comparison against a classical reference, the classical Sobel function used to compute ground truth is applied to a padded version
of the image in which the opposite-edge values are appended along each boundary (temporarily increasing the image dimensions by two). This makes the classical reference reproduce the same wrap-around boundary behavior as the quantum implementation. In the edge-detection images shown in \Cref{sec:Ex2}, the boundary values remain artifacts of the wrap-around and are replaced with a constant padding value for presentation purposes.

\paragraph{Tile-internal pixels}
The shifted images are constructed from the full input image before tiling (\Cref{sec:tiling}). Each tile's data sequences therefore contain correct neighbor information for every pixel in the tile, including those at tile boundaries; tiling itself does not introduce additional error at tile-internal pixel boundaries beyond the per-tile circuit noise. Empirical confirmation appears in \Cref{S-tab:tiling_verification}: the residual standard deviation between full-image and tiled execution under ideal simulation is consistent with shot noise alone.

\section{Extended Hardware Data}
\label{S-app:data}

This section provides the full numeric data underlying the experimental sweeps in \Cref{sec:Ex2}, the calibration-method comparison motivating the choice of angle calibration over expectation-value calibration, and the empirical verification of the
tiling property of \Cref{sec:tiling}.

\subsection{Shot count sweep}
\label{S-app:shot_sweep}

\Cref{S-tab:shot_sweep} gives the residual standard deviation for all 30 configurations of the shot-count sweep (\Cref{sec:exp_Shots}), shown both uncalibrated and after the per-job angle calibration of \Cref{sec:Ex2}. Four patterns are worth highlighting beyond the discussion in the main text:

\begin{itemize}
\item The calibration changes the 2$\times$2 residuals only slightly on all three QPUs. Note that these runs were performed without Pauli twirling. This behavior is consistent with a residual dominated by pixel-dependent error that a two-parameter fit cannot remove, so that the gain from correcting the scale is largely offset by the amplification of this scatter by the inverse of the fitted slope. With twirling, the calibration reduces the 2$\times$2 residual considerably (\Cref{fig:HW_Graphs} and \Cref{S-app:twirling_sweep}).
\item For 4$\times$4 tiles on Marrakesh, the calibrated residuals are substantially larger than the uncalibrated residuals at 500 to 2000 shots ($0.57$--$0.61$ versus $0.25$--$0.26$). This reflects angle calibration amplifying noise in already noisy measurements, since the fitted scale factor overcorrects when the underlying signal-to-noise ratio is poor.
\item For 4$\times$4 tiles on Pittsburgh, the calibration increases the residuals by roughly 50\% to 75\% at every shot count, again consistent with the amplification mechanism above.
\item Kingston is the only QPU on which the angle calibration is roughly neutral at 4$\times$4 tile size, consistent with its overall better fidelity in this study and supporting the interpretation that the calibration's overcorrection on Marrakesh and Pittsburgh reflects device noise rather than a property of the calibration itself.
\end{itemize}

\begin{table}[t]
\centering
\caption{Residual standard deviation for the shot-count sweep (\Cref{sec:exp_Shots}), run without Pauli twirling. Hardware rows are shown by tile size, with
uncalibrated and calibrated columns adjacent so the per-job angle calibration's effect is visible directly. The ideal-simulator baseline (which does not depend on calibration) is reported once per shot count. We did not run 4$\times$4 tile sizes in the ideal simulation due to runtime cost.}
\label{S-tab:shot_sweep}
\begin{tabular}{@{}lrrrr@{}}
\toprule
                & \multicolumn{2}{c}{2$\times$2 Tile} & \multicolumn{2}{c}{4$\times$4 Tile} \\
\cmidrule(lr){2-3} \cmidrule(lr){4-5}
Shots / Environment    & Uncal. & Cal. & Uncal. & Cal. \\
\midrule

\multicolumn{5}{l}{\textbf{250 shots}\hspace{1em}(Ideal: 0.06)} \\
\quad Pittsburgh & 0.11 & 0.12 & 0.22 & 0.38 \\
\quad Marrakesh  & 0.13 & 0.15 & 0.19 & 0.23 \\
\quad Kingston   & 0.12 & 0.13 & 0.19 & 0.26 \\
\multicolumn{5}{l}{\textbf{500 shots}\hspace{1em}(Ideal: 0.05)} \\
\quad Pittsburgh & 0.11 & 0.12 & 0.22 & 0.37 \\
\quad Marrakesh  & 0.11 & 0.12 & 0.26 & 0.61 \\
\quad Kingston   & 0.11 & 0.11 & 0.19 & 0.20 \\
\multicolumn{5}{l}{\textbf{1000 shots}\hspace{1em}(Ideal: 0.03)} \\
\quad Pittsburgh & 0.10 & 0.10 & 0.23 & 0.38 \\
\quad Marrakesh  & 0.11 & 0.12 & 0.25 & 0.57 \\
\quad Kingston   & 0.10 & 0.09 & 0.18 & 0.17 \\
\multicolumn{5}{l}{\textbf{2000 shots}\hspace{1em}(Ideal: 0.02)} \\
\quad Pittsburgh & 0.11 & 0.11 & 0.21 & 0.32 \\
\quad Marrakesh  & 0.11 & 0.11 & 0.25 & 0.58 \\
\quad Kingston   & 0.10 & 0.08 & 0.18 & 0.16 \\
\multicolumn{5}{l}{\textbf{4000 shots}\hspace{1em}(Ideal: 0.02)} \\
\quad Pittsburgh & 0.10 & 0.10 & 0.22 & 0.38 \\
\quad Marrakesh  & 0.10 & 0.11 & 0.23 & 0.39 \\
\quad Kingston   & 0.09 & 0.08 & 0.21 & 0.23 \\
\bottomrule
\end{tabular}
\end{table}

\subsection{Pauli twirling sweep}
\label{S-app:twirling_sweep}

\Cref{S-tab:twirling_sweep} gives the residual standard deviation across Pauli twirling depths for IBM Kingston, after the per-job angle calibration. Twirling depth $T = 0$ corresponds to the untwirled control. At a 2$\times$2 tile size, even minimal twirling
($T = 4$) reduces residual standard deviation by approximately $0.035$ absolute (a 40\% reduction) relative to the untwirled control; further increases in $T$ yield only marginal gains. Note that the untwirled control job in this batch behaves as the runs of \Cref{S-tab:shot_sweep}, with the calibration changing its residual standard deviation only from $0.097$ to $0.087$. With twirling, the calibrated residual drops to approximately $0.05$ at $T = 4$ and to $0.046$ at $T = 8$. This difference is consistent with twirling converting part of the coherent, pixel-dependent error into a more uniform scale contraction that the per-job fit can remove. At a 4$\times$4 tile size, the absolute reduction is larger (from $0.32$ to $0.14$ at $T = 4$ and to $0.10$ at $T = 20$), with smaller further gains beyond $T = 4$.

\begin{table}[t]
\centering
\caption{Residual standard deviation as a function of Pauli twirling depth $T$, after per-job angle calibration, on IBM Kingston with 1000 shots per pixel.}
\label{S-tab:twirling_sweep}
\begin{tabular}{@{}rrr@{}}
\toprule
$T$ & 2$\times$2 Tile & 4$\times$4 Tile \\
\midrule
 0 & 0.09 & 0.32 \\
 4 & 0.05 & 0.14 \\
 8 & 0.05 & 0.12 \\
12 & 0.05 & 0.11 \\
16 & 0.04 & 0.11 \\
20 & 0.05 & 0.10 \\

\bottomrule
\end{tabular}
\end{table}

\subsection{Choice of angle calibration over expectation-value calibration}
\label{S-app-cal_choice}

The calibration applied to all main-text hardware results (\Cref{sec:Ex2}) fits a slope and an intercept on reconstructed angle values $\theta$ rather than on decoded expectation values $\widehat{\mathrm{EV}}$ directly. We chose this approach because angle calibration is more robust against extreme noise: the angle representation enforces $\mathrm{EV} \in [-1, 1]$ by construction after the inverse map $\mathrm{EV} = \cos\hat{\theta}$, whereas a linear scaling applied directly to noisy $\mathrm{EV}$s can produce values outside the physical range $[-1, 1]$ when the fitted scale factor
is large. This effect was particularly pronounced for the noisier 4$\times$4 tile circuits, where direct $\mathrm{EV}$ calibration occasionally produced clearly unphysical decoded values. For the untwirled 2$\times$2 runs of~\Cref{S-tab:shot_sweep}, the calibrated and uncalibrated residuals are close, for the reasons discussed in~\Cref{S-app:shot_sweep}.
\Cref{S-app:scale_fit} details the fitting procedure.

\subsection{Tiling verification}
\label{S-app:tiling_verification}
To empirically verify the claim in \Cref{sec:tiling} that tiling does not introduce additional error at tile boundaries beyond per-tile circuit noise, we compared ideal-simulation outputs of \texttt{MonSobel} running on the full input image against the same image partitioned into 2$\times$2 tiles. \Cref{S-tab:tiling_verification} reports the residual standard deviation of the difference between the two outputs across three test images.

\begin{table}[t]
\centering
\caption{Empirical verification of the tiling property of \Cref{sec:tiling}. The residual standard deviation between full-image and tiled execution under ideal simulation is at or below the value of $\approx 0.045$ expected from the shot noise of two independent runs at 1000 shots per pixel ($\sqrt{2/1000}$), indicating no tiling-induced systematic error.}
\label{S-tab:tiling_verification}
\begin{tabular}{@{}lrr@{}}
\toprule
Image & Residual Mean & Residual Stdev. \\
\midrule
Randomized 8$\times$8   & $-0.00485$ & $0.038$ \\
Randomized 16$\times$16 & $0.00271$ & $0.040$ \\
Jeep 64$\times$64        & $-0.00104$ & $0.044$ \\
\bottomrule
\end{tabular}
\end{table}

The residual means are within $0.005$ of zero, and the residual standard deviations are within shot-noise expectations for the chosen shot count, confirming that tiling preserves the encoded arithmetic up to statistical noise.

\section*{Acknowledgment}
This research was supported by the U.S. Department of Energy (DOE) through the Office of Science, Office of Advanced Scientific Computing Research (ASCR) Accelerated Research in Quantum Computing, project ``AQuA-DATA: Advanced Quantum Algorithms for Diverse Applications and Theoretical Advancements in Science,'' under Contract No.~DE-AC02-05CH11231. This research used resources of the Oak Ridge Leadership Computing Facility, which is a DOE Office of Science User Facility supported under Contract DE-AC05-00OR22725, including access to IBM QPUs through its Quantum Computing User Program (QCUP). This research also used resources of the National Energy Research Scientific Computing Center (NERSC), a DOE Office of Science User Facility located at Lawrence Berkeley National Laboratory, operated under Contract No.~DE-AC02-05CH11231, including additional IBM QPU access through its QCAN program and simulation runs on the Perlmutter supercomputer.
The authors used Claude Opus 5.5 and Fable 5.2 to review, edit, and proofread the text and to assist with the literature review in Sections~I and~II. The authors checked all suggestions and references produced with these tools and take full responsibility for the content of this article.

\bibliographystyle{IEEEtran}

\bibliography{template}
\end{document}